\RequirePackage{fix-cm}
\documentclass[aps,pra,reprint,onecolumn,superscriptaddress,amsmath,longbibliography,showkeys]{revtex4-2}

\usepackage[T1]{fontenc}
\usepackage{amsmath,amsthm}
\usepackage{newtxtext,newtxmath}
\DeclareMathAlphabet{\mathcal}{OMS}{cmsy}{m}{n}
\usepackage{microtype}
\usepackage[letterpaper,left=1in,right=1in,top=0.95in,bottom=0.95in]{geometry}
\usepackage{etoolbox}
\usepackage{enumitem}
\usepackage{graphicx}
\usepackage[colorlinks=true,citecolor=blue,linkcolor=blue,urlcolor=blue]{hyperref}

\allowdisplaybreaks
\appto\normalsize{%
\abovedisplayskip=9pt plus 2pt minus 2pt
\belowdisplayskip=9pt plus 2pt minus 2pt
\abovedisplayshortskip=5pt plus 2pt minus 1pt
\belowdisplayshortskip=5pt plus 2pt minus 1pt
}

\newtheoremstyle{paperstyle}
{8pt plus 2pt minus 2pt}
{8pt plus 2pt minus 2pt}
{\normalfont}
{}
{\bfseries}
{.}
{.5em}
{}
\theoremstyle{paperstyle}
\newtheorem{theorem}{Theorem}

\newtheorem{lemma}{Lemma}
\newtheorem{corollary}{Corollary}

\makeatletter
\renewenvironment{proof}[1][\proofname]{\par
\pushQED{\qed}%
\normalfont \topsep6\p@\@plus3\p@\@minus2\p@\relax
\trivlist
\item[\hskip\labelsep \bfseries #1\@addpunct{.}]\ignorespaces
}{%
\popQED\endtrivlist\@endpefalse
}
\let\orig@frontmatter@foot@mark\frontmatter@foot@mark
\def\frontmatter@foot@mark#1#2{%
\ifnum#1=1\relax
\orig@frontmatter@foot@mark{2}{#2}%
\else\ifnum#1=2\relax
\orig@frontmatter@foot@mark{1}{#2}%
\else
\orig@frontmatter@foot@mark{#1}{#2}%
\fi\fi
}
\def\frontmatter@footnote@produce@footnote{%
\global\let\@FMN@first\@empty
\global\let\@FMN@second\@empty
\global\let\@FMN@rest\@empty
\def\@TBN@opr##1##2{%
\ifnum##1=1\relax
\g@addto@macro\@FMN@first{\present@FM@footnote{1}{##2}}%
\else\ifnum##1=2\relax
\g@addto@macro\@FMN@second{\present@FM@footnote{2}{##2}}%
\else
\g@addto@macro\@FMN@rest{\present@FM@footnote{##1}{##2}}%
\fi\fi
}%
\@FMN@list
\global\let\@FMN@list\@empty
\@FMN@first
\@FMN@second
\@FMN@rest
\global\let\@FMN@first\@empty
\global\let\@FMN@second\@empty
\global\let\@FMN@rest\@empty
}
\let\frontmatter@footnote@produce\frontmatter@footnote@produce@footnote
\makeatother

\newcommand{\Tr}{\operatorname{Tr}}
\newcommand{\D}{\mathcal D}
\newcommand{\R}{\mathbb R}
\newcommand{\C}{\mathbb C}
\newcommand{\ellim}{\ell_{\mathrm{im}}}
\newcommand{\disc}{\operatorname{disc}}
\newcommand{\proofstep}[1]{\par{\bfseries\boldmath #1}\ \ignorespaces}
\newcommand{\proofstepinline}[1]{{\bfseries\boldmath #1}\ \ignorespaces}

\hypersetup{
pdftitle={Detecting Set Imaginarity via Bargmann Invariants: The Exact Minimal Orders for Arbitrary Mixed-State Sets},
pdfauthor={Jiaming Shen, Shao-Ming Fei, Songya Ma},
pdfsubject={Quantum information: Bargmann invariants and set imaginarity},
pdfkeywords={set imaginarity, Bargmann invariants, minimal order, pairwise realifiability, common-real bases}
}
\begin{document}

\title{Detecting set imaginarity via Bargmann invariants: The exact minimal orders for arbitrary mixed-state sets}

\author{Jiaming Shen}
\affiliation{School of Mathematics and Statistics, Henan University, Kaifeng 475004, China}
\affiliation{Institute of Mathematics, Henan Academy of Sciences, Zhengzhou 450046, China}
\author{Shao-Ming Fei}
\email[Contact author: ]{feishm@cnu.edu.cn}
\affiliation{School of Mathematical Sciences, Capital Normal University, Beijing 100048, China}
\author{Songya Ma}
\email[Contact author: ]{masy@henu.edu.cn}
\affiliation{School of Mathematics and Statistics, Henan University, Kaifeng 475004, China}
\affiliation{Institute of Mathematics, Henan Academy of Sciences, Zhengzhou 450046, China}

\begin{abstract}
A set of $n$ mixed states in dimension $d$ exhibits set imaginarity if it admits no common-real basis in which all states are real, and nonreal Bargmann invariants witness this property.
We determine the exact minimal order of Bargmann invariants whose reality guarantees a common-real basis: both under the simple-spectrum condition and in all finite-order cases, this minimal order equals $3d-3$ for all $d\geq3$.
To test whether pairwise checks simplify detection, we also examine pairwise-realifiable sets of $n\geq3$ states, in which every pair admits a common-real basis.
Under the simple-spectrum condition, we prove that it suffices to test Bargmann invariants involving at least three distinct states, with minimal order in $[2d-1,3d-3]$ for $d\geq3$.
Without the simple-spectrum condition, however, in every case with $n\geq3$ where no finite-order criterion exists, there still exist pairwise-realifiable sets that have real Bargmann invariants at every order yet admit no common-real basis; pairwise realifiability therefore cannot make the minimal order finite in these cases.
\end{abstract}


\maketitle

\section{Introduction}
\label{sec:intro}

Relative to a given basis, a quantum state is free if its density matrix is real; otherwise, it exhibits quantum imaginarity~\cite{HickeyGour2018}.
As an important quantum resource, quantum imaginarity plays operational roles in quantum tasks including state conversion, distillation and discrimination~\cite{WuImaginarityOperational,WuImaginarityQuantification}.
A distinct question emerges when a set of states is considered collectively: the set is free of set imaginarity if a common-real basis exists in which all its states are simultaneously real, and otherwise it exhibits set imaginarity~\cite{Fernandes2024,LiWagnerZhang2026}.
Such a common-real basis finds direct application in quantum multiparameter estimation, helping overcome incompatibility obstacles and, for pure-state models, guaranteeing target-independent optimal measurements~\cite{MiyazakiMatsumoto2022}.
This property is basis independent, analogous to being free of set coherence, which requires all states to be simultaneously diagonal in a common basis~\cite{Designolle2021,Wang2026SetCoherence,PanGuoWang2026SetCoherence}.

To address the existence of such a common basis, it is natural to seek invariants under common unitary transformations.
The Bargmann invariants, which generalize the Pancharatnam-Berry cycle phase for pure states~\cite{Pancharatnam1956,Berry1984,MukundaSimon1993}, provide precisely such quantities~\cite{Bargmann1964,Oszmaniec2024}.
For an ordered sequence of $m$ pure states $(|\psi_1\rangle,|\psi_2\rangle,\ldots,|\psi_m\rangle)$, the Bargmann invariant is given by the product of their overlaps, $\Tr(P_1P_2\cdots P_m)=\prod_{j=1}^m\langle\psi_j|\psi_{j+1}\rangle$, where $|\psi_{m+1}\rangle=|\psi_1\rangle$ and $P_j=|\psi_j\rangle\langle\psi_j|$.
For mixed states, it generalizes to traces of ordered products of the density operators, $\Tr(\rho_{i_1}\rho_{i_2}\cdots\rho_{i_m})$, referred to as trace words, where each state may appear repeatedly and the number of factors $m$ is the word length.
Since the trace is basis independent, a nonvanishing imaginary part of a Bargmann invariant witnesses set imaginarity: it rules out the existence of a common-real basis~\cite{Fernandes2024}.
For any fixed word, the cycle test estimates $\operatorname{Re}\Tr(\rho_{i_1}\rho_{i_2}\cdots\rho_{i_m})$, and applying a phase gate to the ancilla qubit, or equivalently measuring it in the Pauli-$Y$ basis, yields the imaginary part, so the complex value of the trace word can be estimated experimentally~\cite{Oszmaniec2024}.
When classical descriptions are available for some of the states, generalized cycle tests further reduce the required circuit overhead~\cite{Simonov2025Estimation}.
Bargmann invariants of arbitrary order can also be measured via the quantum switch~\cite{Azado2025QuantumSwitch}.

Beyond measurement schemes, Bargmann invariants have been used to construct unitary-invariant witnesses of imaginarity for sets of quantum states~\cite{Fernandes2024,LiTan2025}, and their attainable ranges and geometric boundaries have been systematically characterized~\cite{ZhangXieLi2025Geometry,Xu2026NumericalRanges,Pratapsi2025}.
They have also been applied to characterize projective unitary equivalence of finite frames~\cite{ChienWaldron2016} and local unitary equivalence and entanglement of multipartite quantum states~\cite{ZhangXieTao2025Bargmann}.
For set imaginarity itself, criteria and quantifiers for qubit sets have been studied~\cite{LiWagnerZhang2026,Guo2026SetImaginarity}.

For a general set of $n$ mixed states, a nonreal trace word rules out a common-real basis.
The converse, however, does not hold in general: all trace words up to a prescribed length may be real even when no common-real basis exists.
One way to determine whether a common-real basis exists is to characterize the set up to a common unitary transformation.
It has been shown that the real and imaginary parts of all trace words up to length $d^2$ suffice to certify the existence of a common-real basis~\cite{Oszmaniec2024,Razmyslov1974,Procesi1976,Specht1940}.

When only the reality of trace words is considered, a natural question is whether a finite word length still suffices to detect set imaginarity, and if so, what the minimal word length is.
To quantify this threshold, we define the minimal order $\ellim(d,n)$ as the smallest nonnegative integer $L$ such that, for any set of $n$ states in dimension $d$, reality of all trace words up to length $L$ guarantees a common-real basis, with $\ellim(d,n)=\infty$ if no finite $L$ suffices.
Similarly, because almost all state sets admit a real linear combination with simple spectrum, meaning that all eigenvalues are distinct~\cite{WangGuo2026}, we denote by $\ellim^{\mathrm{simp}}(d,n)$ the corresponding minimal order for such generic sets.

Existing results have determined these orders in several cases.
For qubit sets, the two orders coincide: $\ellim(2,2)=\ellim^{\mathrm{simp}}(2,2)=0$ and $\ellim(2,n)=\ellim^{\mathrm{simp}}(2,n)=3$ for $n\geq3$~\cite{LiWagnerZhang2026}. Beyond qubits, Wang and Guo established that $\ellim(3,n)=6$ and $\ellim(4,2)=\ellim^{\mathrm{simp}}(4,n)=9$ for $n\geq2$~\cite{WangGuo2026}. They also proved that $\ellim^{\mathrm{simp}}(d,n)$ is finite, and $\ellim(d,n)$ is finite if and only if $n=2$ with $d\leq7$, $n=3$ with $d\leq5$ or $n\geq4$ with $d\leq3$. The exact values of $\ellim(d,n)$ remained unknown for the remaining five finite-order cases: $(d,n)=(4,3),(5,2),(5,3),(6,2)$ and $(7,2)$.
For $\ellim^{\mathrm{simp}}(d,n)$, only nonmatching upper and lower bounds were obtained for $d\geq5$~\cite{WangGuo2026}.

In this paper, we determine the exact minimal orders for arbitrary mixed-state sets in all finite-order cases and under the simple-spectrum condition.
Under the simple-spectrum condition, we prove that $\ellim^{\mathrm{simp}}(d,n)=3d-3$ for all $d\geq3$ and $n\geq2$, reducing the maximal word length from $O(d^2)$ to $O(d)$ and closing all previously open intervals for $d\geq5$.
Without this condition, $\ellim(d,n)=3d-3$ still holds in every finite-order case with $d\geq3$, settling all five previously open cases.
We also uncover the spectral and block structures behind this boundary, showing in particular that for every reducible set in the finite-order cases, real trace words of length at most $3d-6$ already suffice to decide whether a common-real basis exists.

A natural simplification when checking a set of $n\geq3$ states is to certify every pair first, which automatically renders all binary trace words real.
For such pairwise-realifiable sets under the simple-spectrum condition, we prove that it suffices to test trace words involving at least three distinct labels, with minimal order in $[2d-1,3d-3]$ for $d\geq3$.
Without the simple-spectrum condition, however, in every infinite-order case with $n\geq3$ there still exist pairwise-realifiable sets of positive-definite states that have real trace words at every length yet admit no common-real basis, so all-order obstructions persist and pairwise realifiability does not alter the finiteness boundary for $n\geq3$.

The remainder of this paper is organized as follows.
Section~\ref{sec:results} formally defines set imaginarity and Bargmann invariants, and presents our main results: Sec.~\ref{sec:simple-spectrum} establishes the exact minimal order under the simple-spectrum condition, Sec.~\ref{sec:unconditional} determines the exact unconditional minimal orders for all finite-order cases, and Sec.~\ref{sec:pairwise} analyzes pairwise-realifiable sets of states together with all-order obstructions.
Section~\ref{sec:conclusions} concludes and discusses some open problems.
Detailed proofs are deferred to Appendices~\ref{app:thm1}--\ref{app:pairwise}.

\section{Main results}
\label{sec:results}

Consider quantum systems of dimension $d\geq2$.
Let $\D(\C^d)$ be the set of density operators on $\C^d$.
Denote by $I_d$, or simply $I$ when the dimension is clear from context, the identity operator and by $\operatorname{Sym}_d(\R)$ the space of real symmetric $d\times d$ matrices.
Relative to a fixed orthonormal basis, a state $\rho\in\D(\C^d)$ is free if its density matrix is real, namely, $\rho=\overline{\rho}=\rho^{\mathsf T}$~\cite{HickeyGour2018}.

For a single state $\rho$, the spectral theorem yields a unitary $U_\rho$ with $U_\rho\rho U_\rho^\dagger=\operatorname{diag}(p_1,p_2,\ldots,p_d)$, where $p_i\geq0$ and $\sum_{i=1}^d p_i=1$.
Hence, $\rho$ is real in its eigenbasis.
Nevertheless, for a set of states, a basis that renders one state real may fail to render the others real.
This motivates the question of whether a single basis can render the whole set real, giving rise to the basis-independent notion of set imaginarity~\cite{Fernandes2024,LiWagnerZhang2026}.
Let $\boldsymbol\rho=(\rho_1,\rho_2,\ldots,\rho_n)\in\D(\C^d)^n$ with $n\geq2$.
The set $\boldsymbol\rho$ is \emph{free of set imaginarity} if there exists a unitary $U$ such that
\begin{equation}
\label{eq:set-realifiable}
U\rho_j U^\dagger\in\operatorname{Sym}_d(\R),\qquad j=1,2,\ldots,n.
\end{equation}
Otherwise, the set exhibits \emph{set imaginarity}.
Equivalently, $\boldsymbol\rho$ is free of set imaginarity, or \emph{realifiable}, if and only if there exists an orthonormal basis in which every $\rho_j$ is real.
Such a basis is referred to as a \emph{common-real basis} of the set.

To detect set imaginarity via Bargmann invariants, we use words over $\{1,2,\ldots,n\}$ to record the order of factors in a product.
Write a nonempty word of length $q=|w|\geq1$ as $w=(i_1,i_2,\ldots,i_q)$ with $i_j\in\{1,2,\ldots,n\}$ ($j=1,2,\ldots,q$).
By convention, the empty word of length $0$ represents the identity operator $I_d$.
For each nonempty word $w$, we define the Bargmann invariant
\begin{equation}
\label{eq:bargmann-invariant}
\Delta_w(\boldsymbol\rho)=\Tr\bigl(w(\boldsymbol\rho)\bigr),\qquad w(\boldsymbol\rho)=\rho_{i_1}\rho_{i_2}\cdots\rho_{i_q}.
\end{equation}
Repeated labels are allowed, so the same state may appear multiple times in $w(\boldsymbol\rho)$; a word involving at most two distinct labels is called a \emph{binary word}.
If a common-real basis exists, every $\rho_j$ is real in that basis, so every trace word is real.
Since $\Delta_w(\boldsymbol\rho)$ is invariant under common unitary transformations $\rho_j\mapsto U\rho_j U^\dagger$, a word $w$ with $\operatorname{Im}\Delta_w(\boldsymbol\rho)\neq0$ rules out a common-real basis~\cite{Fernandes2024}.
Moreover, trace words obey two symmetries that simplify testing their reality: by cyclicity of the trace, $\Delta_w(\boldsymbol\rho)$ is unchanged under cyclic shifts of $w$, and by Hermiticity, $\overline{\Delta_w(\boldsymbol\rho)}=\Delta_{w^{\mathrm{rev}}}(\boldsymbol\rho)$, where $w^{\mathrm{rev}}=(i_q,i_{q-1},\ldots,i_1)$ is the reversed word.
In particular, $\Delta_w(\boldsymbol\rho)\in\R$ whenever $w$ is cyclically equivalent to $w^{\mathrm{rev}}$.

Let $\mathcal W_L^{(n)}$ denote the set of nonempty words of length at most $L$ over $\{1,2,\ldots,n\}$, with $\mathcal W_0^{(n)}=\varnothing$.
We define the \emph{minimal order} $\ellim(d,n)$ to be the smallest $L\in\mathbb N_0=\{0,1,2,\ldots\}$ such that
\begin{equation}
\label{eq:def-ell-im}
\Delta_w(\boldsymbol\rho)\in\R\quad\bigl(\forall\, w\in\mathcal W_L^{(n)}\bigr)
\quad\Longrightarrow\quad
\boldsymbol\rho\text{ admits a common-real basis}
\end{equation}
holds for every $\boldsymbol\rho\in\D(\C^d)^n$.
If no such finite $L$ exists, we set $\ellim(d,n)=\infty$, whereas $\ellim(d,n)=0$ means that every set in $\D(\C^d)^n$ admits a common-real basis.
Establishing $\ellim(d,n)=L$ for $L\geq1$ requires matching upper and lower bounds.
The upper bound shows that the reality of all trace words in $\mathcal W_L^{(n)}$ guarantees a common-real basis for every $\boldsymbol\rho\in\D(\C^d)^n$.
The lower bound exhibits a set that admits no common-real basis while all its trace words in $\mathcal W_{L-1}^{(n)}$ are real.


\subsection{\texorpdfstring{$\ellim^{\mathrm{simp}}(d,n)$}{l\_im\textasciicircum simp(d,n)} under the simple-spectrum condition}
\label{sec:simple-spectrum}

Let $\D_{d,n}^{\mathrm{simp}}$ be the subset of $\D(\C^d)^n$ consisting of all sets $\boldsymbol\rho=(\rho_1,\rho_2,\ldots,\rho_n)$ such that $\operatorname{span}_{\R}\{\rho_1,\rho_2,\ldots,\rho_n\}$ contains a Hermitian matrix with \emph{simple spectrum}, meaning that all $d$ eigenvalues are distinct.
As shown in Ref.~\cite{WangGuo2026}, $\D_{d,n}^{\mathrm{simp}}$ is an open, dense, and full-measure subset of $\D(\C^d)^n$.
We define $\ellim^{\mathrm{simp}}(d,n)$ to be the smallest $L\in\mathbb N_0$ such that Eq.~\eqref{eq:def-ell-im} holds for every $\boldsymbol\rho\in\D_{d,n}^{\mathrm{simp}}$, with $\ellim^{\mathrm{simp}}(d,n)=\infty$ if no such finite $L$ exists.

The simple-spectrum condition yields a rank-one spectral projection expressible as a polynomial of degree at most $d-1$ in a real linear combination of the states, which leads to the word-length bound $3d-3$.
We have the following theorem, proved in Appendix~\ref{app:thm1}.

\begin{theorem}\label{thm:simp-exact-all}
Let $d\geq2$ and $n\geq2$.
The exact minimal order on $\D_{d,n}^{\mathrm{simp}}$ is given by
\begin{equation}
\label{eq:ell-im-simp-exact}
\ellim^{\mathrm{simp}}(d,n)=
\begin{cases}
0,& d=2,\ n=2,\\
3,& d=2,\ n\geq3,\\
3d-3,& d\geq3,\ n\geq2.
\end{cases}
\end{equation}
Consequently, for all $d\geq3$ and $n\geq2$, a set $\boldsymbol\rho=(\rho_1,\rho_2,\ldots,\rho_n)\in\D_{d,n}^{\mathrm{simp}}$ admits a common-real basis if and only if
\begin{equation}
\label{eq:simp-criterion-all}
\operatorname{Im}\Delta_w(\boldsymbol\rho)=0\qquad\forall\, w\in\mathcal W_{3d-3}^{(n)}.
\end{equation}
Moreover, since $\D_{d,n}^{\mathrm{simp}}\subset\D(\C^d)^n$, we have $\ellim(d,n)\geq\ellim^{\mathrm{simp}}(d,n)=3d-3$ for all $d\geq3$ and $n\geq2$.
\end{theorem}

Theorem~\ref{thm:simp-exact-all} recovers the known results $\ellim^{\mathrm{simp}}(2,2)=0$ and $\ellim^{\mathrm{simp}}(2,n)=3$ for $n\geq3$~\cite{LiWagnerZhang2026}, as well as $\ellim^{\mathrm{simp}}(3,n)=6$ and $\ellim^{\mathrm{simp}}(4,n)=9$ for $n\geq2$~\cite{WangGuo2026}.
For all $d\geq5$ and $n\geq2$, it settles the exact minimal order $\ellim^{\mathrm{simp}}(d,n)=3d-3$, closing the previously open intervals $[10,15]$, $[12,22]$ and $[14,26]$ for $d=5,6,7$, together with $[2d,d^2]$ for $d\geq8$ in Ref.~\cite{WangGuo2026}.

Operationally, estimating a trace word of length $m$ via a standard cycle test requires $m$ state copies, $m$ state registers, and an ancilla qubit~\cite{Oszmaniec2024}, while constant-depth implementations require additional ancilla qubits~\cite{Quek2024}.
The real and imaginary parts of all trace words up to length $d^2$ characterize the set up to a common unitary transformation~\cite{Oszmaniec2024,Razmyslov1974,Procesi1976}, whereas the simple-spectrum criterion uses only the imaginary parts of trace words up to length $3d-3$.
Using word length $3d-3$ instead of $d^2$ reduces the required state copies and maximal circuit width from quadratic $O(d^2)$ to linear $O(d)$, e.g., further lowering the $d=7$ bound from $26$ in Ref.~\cite{WangGuo2026} to $18$ and reducing the $d=8$ bound from $64$ to $21$ [Fig.~\ref{fig:completeness-landscape}(a)].

For every $d\geq3$ and $n\geq2$, this order is attained by an explicit set of positive-definite states in $\D_{d,n}^{\mathrm{simp}}$: all its trace words of length at most $3d-4$ are real, while some word of length $3d-3$ is nonreal.
In the minimal nontrivial case $d=3$ and $n=2$, every binary word of length at most $5$ is cyclically equivalent to its reverse, so all binary trace words up to length $5$ are real.
Consider the positive-definite qutrit pair
\begin{equation}
\label{eq:qutrit-fullrank-example}
\rho_1=\operatorname{diag}\!\left(\frac{1}{6},\frac{1}{3},\frac{1}{2}\right),\qquad
\rho_2=\frac{1}{12}
\begin{pmatrix}
3&1+\mathrm i&1\\
1-\mathrm i&4&1\\
1&1&5
\end{pmatrix}.
\end{equation}
Here $\rho_1$ has simple spectrum, while the length-$6$ trace word satisfies $\operatorname{Im}\Tr(\rho_1^2\rho_2\rho_1\rho_2^2)=-1/186624\neq0$, so the pair exhibits set imaginarity.
For $d\geq4$, Lemma~\ref{lem:lowbounds} and Eq.~\eqref{eq:highdim-lower-bound-states} in Appendix~\ref{app:thm1} construct an analogous positive-definite pair $(\rho_1,\rho_2)$ whose trace words up to length $3d-4$ are all real, while the length-$(3d-3)$ trace word $\Tr(\rho_1^{d-3}\rho_2\rho_1^{d-2}\rho_2\rho_1^{d-1}\rho_2)$ is nonreal.

By Theorem~\ref{thm:simp-exact-all}, for $d\geq3$, if all trace words of a set up to length $3d-3$ are real yet no common-real basis exists, then every real linear combination of the states has a repeated eigenvalue.
Indeed, irreducible pairs of Hermitian matrices whose every real linear combination has a repeated eigenvalue exist in dimension $8$ and above~\cite{Laffey1983,Lawrence2019}; for pairs of states, irreducible examples that have real trace words at every length yet admit no common-real basis also arise starting from dimension $8$~\cite{GarciaTener2012UET,WangGuo2026}.

\subsection{Exact \texorpdfstring{$\ellim(d,n)$}{l\_im(d,n)} for all finite-order cases}
\label{sec:unconditional}

Without the simple-spectrum condition, we have the following conclusion for every finite-order case. See the proof in Appendix~\ref{app:thm2}.

\begin{theorem}\label{thm:unconditional-exact}
In the finite-order range, the minimal order takes the following exact values:
\begin{equation}
\label{eq:unconditional-exact-values}
\ellim(d,n)=
\begin{cases}
0,& d=2,\ n=2,\\
3,& d=2,\ n\geq3,\\
3d-3,& 3\leq d\leq7,\ n=2;\text{ or }3\leq d\leq5,\ n=3;\text{ or }d=3,\ n\geq4.
\end{cases}
\end{equation}
Consequently, for every such pair $(d,n)$ with $d\geq3$, $\boldsymbol\rho\in\D(\C^d)^n$ admits a common-real basis if and only if $\operatorname{Im}\Delta_w(\boldsymbol\rho)=0$ for all $w\in\mathcal W_{3d-3}^{(n)}$.
\end{theorem}

Theorem~\ref{thm:unconditional-exact} determines the exact minimal order $\ellim(d,n)$ across the entire finite-order range, recovering the known values $\ellim(2,2)=0$ and $\ellim(2,n)=3$ for $n\geq3$~\cite{LiWagnerZhang2026}, as well as $\ellim(3,n)=6$ for $n\geq2$ and $\ellim(4,2)=9$~\cite{WangGuo2026}, and settling all five previously open cases $\ellim(4,3)$, $\ellim(5,2)$, $\ellim(5,3)$, $\ellim(6,2)$ and $\ellim(7,2)$.
Table~\ref{tab:complete-phase-diagram} summarizes these exact minimal orders alongside $\ellim^{\mathrm{simp}}(d,n)$, with newly established entries in bold.
\begin{table}[!htbp]
\caption{Exact minimal orders $\ellim(d,n)$ and $\ellim^{\mathrm{simp}}(d,n)$. Bold entries are the values newly established in Theorems~\ref{thm:simp-exact-all} and~\ref{thm:unconditional-exact}; unbolded entries are known from Refs.~\cite{LiWagnerZhang2026,WangGuo2026}.}
\label{tab:complete-phase-diagram}
\centering
\begin{minipage}{0.85\linewidth}
\begin{ruledtabular}
\begin{tabular}{ccccc}
$d$ & $\ellim(d,2)$ & $\ellim(d,3)$ & $\ellim(d,n\geq4)$ & $\ellim^{\mathrm{simp}}(d,n\geq2)$ \\
\colrule
$2$ & $0$ & $3$ & $3$ & $0$ for $n=2$; $3$ for $n\geq3$ \\
$3$ & $6$ & $6$ & $6$ & $6$ \\
$4$ & $9$ & $\mathbf{9}$ & $\infty$ & $9$ \\
$5$ & $\mathbf{12}$ & $\mathbf{12}$ & $\infty$ & $\mathbf{12}$ \\
$6$ & $\mathbf{15}$ & $\infty$ & $\infty$ & $\mathbf{15}$ \\
$7$ & $\mathbf{18}$ & $\infty$ & $\infty$ & $\mathbf{18}$ \\
$\geq8$ & $\infty$ & $\infty$ & $\infty$ & {\bfseries\boldmath $3d-3$} \\
\end{tabular}
\end{ruledtabular}
\end{minipage}
\end{table}

As shown in Appendix~\ref{app:thm2}, the exact order $3d-3$ in the unconditional finite-order cases stems from two structural features.
For an irreducible set, once some real linear combination has a simple eigenvalue, real trace words of length at most $3d-3$ suffice to decide whether a common-real basis exists; by the Clifford-module dimension bound~\cite{AtiyahBottShapiro1964} and Shapiro's cubic theorem~\cite{Shapiro1982Cubic}, such a combination always exists in every finite-order case with $d\geq3$.

By contrast, in the finite-order cases, every reducible set, meaning one with a nontrivial common invariant subspace, is already decided by real trace words of length at most $3d-6$.
Corollary~\ref{cor:structural-consequences} in Appendix~\ref{app:thm2} then implies that, in every finite-order case with $3\leq d\leq7$, any set whose first nonreal trace word appears beyond length $3d-6$, and in particular at length $3d-3$, must be irreducible; moreover, for $d=5$ and $n\geq4$, the jump from $\ellim(5,3)=12$ to $\ellim(5,n)=\infty$ originates solely from an irreducible four-dimensional obstruction inside a $4+1$ orthogonal block decomposition.

\begin{figure}[!htbp]
\centering
\includegraphics[width=0.85\linewidth]{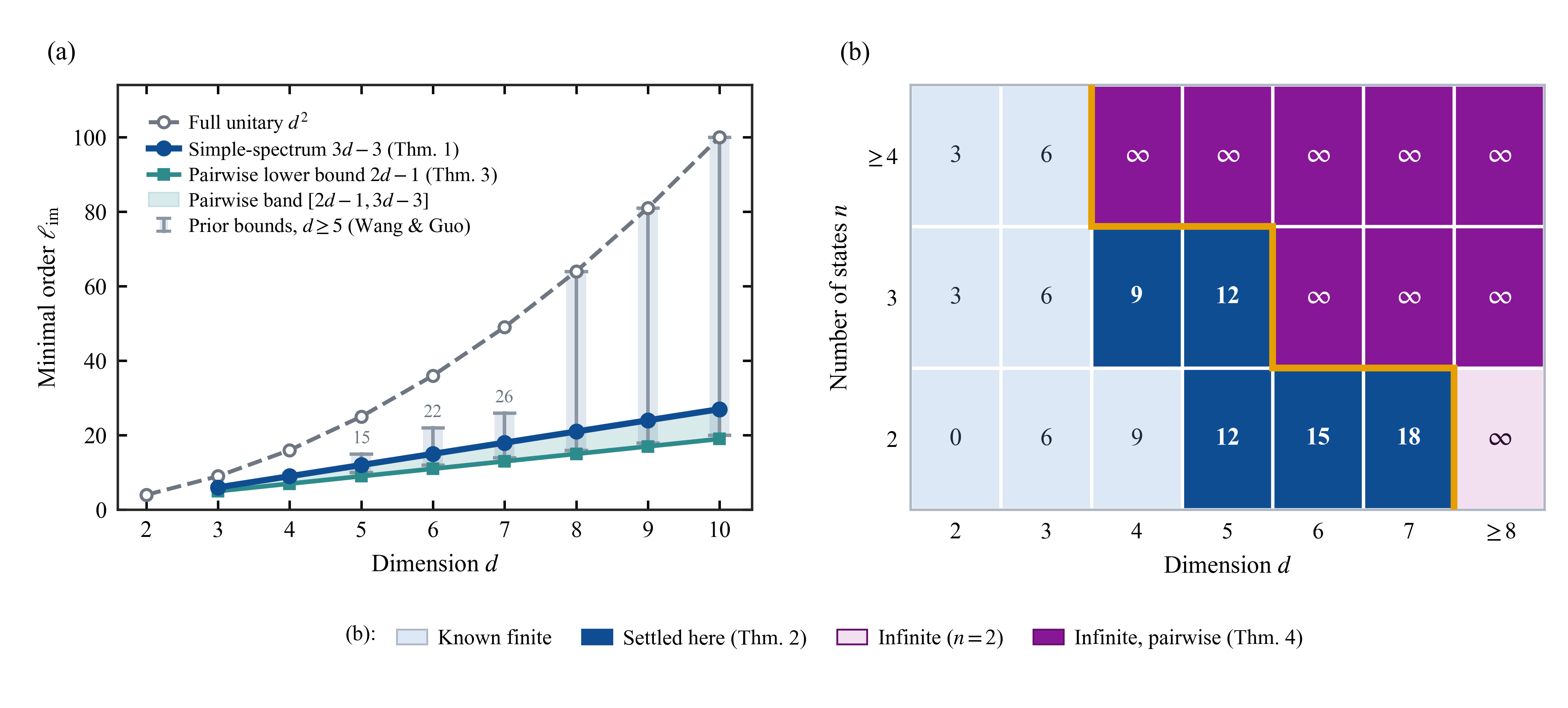}
\caption{Minimal word lengths for testing set imaginarity with Bargmann invariants.
(a)~Minimal order under the simple-spectrum condition. The exact value $3d-3$ for $d\geq3$ (Theorem~\ref{thm:simp-exact-all}, dark blue) is compared with the full unitary bound $d^2$~\cite{Oszmaniec2024,Razmyslov1974,Procesi1976} (dashed gray) and the prior bounds of Ref.~\cite{WangGuo2026} for $d\geq5$ (gray bars). The teal band marks the interval $[2d-1,3d-3]$ for pairwise-realifiable sets with $d\geq3$ and $n\geq3$ (Theorem~\ref{thm:pairwise-order}). For $d\geq3$, Theorem~\ref{thm:unconditional-exact} gives the same value $3d-3$ in every finite-order case without requiring a simple spectrum.
(b)~Unconditional minimal order $\ellim(d,n)$. Light blue cells show known finite values~\cite{LiWagnerZhang2026,WangGuo2026}, and dark blue cells highlight the five values newly settled in Theorem~\ref{thm:unconditional-exact}. Light purple cells indicate infinite minimal order for $n=2$, and dark purple cells remain infinite even for pairwise-realifiable sets (Theorem~\ref{thm:pairwise-obstruction}). The amber stepped line marks the finiteness boundary of Ref.~\cite{WangGuo2026}.}
\label{fig:completeness-landscape}
\end{figure}

Figure~\ref{fig:completeness-landscape} visualizes the full landscape: panel~(a) compares the linear scaling $3d-3$ against the full unitary bound $d^2$, prior intervals and the pairwise lower bound $2d-1$, while panel~(b) displays the unconditional phase diagram, the finiteness boundary and the infinite-order cases that persist under pairwise realifiability.

\subsection{Pairwise-realifiable sets of states}
\label{sec:pairwise}

Consider a set of $n\geq3$ states $\boldsymbol\rho=(\rho_1,\rho_2,\ldots,\rho_n)\in\D(\C^d)^n$.
A set $\boldsymbol\rho$ is called \emph{pairwise realifiable} if every pair $(\rho_i,\rho_j)$ with $i\neq j$ admits a common-real basis.
Clearly, if $\boldsymbol\rho$ is realifiable, then it is also pairwise realifiable, whereas the converse does not hold in general.
From the viewpoint of detecting set imaginarity, this raises a natural question: does certifying every pair already reduce the required word length or alter the finiteness boundary?
Since pairwise realifiability already renders every binary trace word real, any Bargmann-invariant criterion for such sets must rely on words involving at least three distinct labels.
Under the simple-spectrum condition, we have the following theorem, proved in Appendix~\ref{app:thm3}.

\begin{theorem}\label{thm:pairwise-order}
\begin{enumerate}[label=(\roman*),leftmargin=*]
\item For $d\geq 2$ and $n\geq3$, any pairwise-realifiable set $\boldsymbol\rho\in\D_{d,n}^{\mathrm{simp}}$ admits a common-real basis if and only if $\operatorname{Im}\Delta_w(\boldsymbol\rho)=0$ for every word $w\in\mathcal W_{3d-3}^{(n)}$ containing at least three distinct labels.
\item For $d\geq3$ and $n\geq3$, there exists a pairwise-realifiable set $\boldsymbol\rho=(\rho_1,\rho_2,\ldots,\rho_n)\in\D_{d,n}^{\mathrm{simp}}$ of pairwise distinct, positive-definite states such that $\operatorname{Im}\Delta_w(\boldsymbol\rho)=0$ for every word $w\in\mathcal W_{2d-2}^{(n)}$, whereas $\operatorname{Im}\Tr(\rho_1^{d-2}\rho_2\rho_1^{d-1}\rho_3)\neq0$ at word length $2d-1$.
\end{enumerate}
Consequently, the smallest order $L$ for which Eq.~\eqref{eq:def-ell-im} holds over all pairwise-realifiable sets in $\D_{d,n}^{\mathrm{simp}}$ lies in $[2d-1,3d-3]$ for all $d\geq3$ and $n\geq3$.
For $d=2$, $L$ equals $3$ as every qubit pair is realifiable and $\ellim^{\mathrm{simp}}(2,n)=3$.
\end{theorem}

We next examine whether the simple-spectrum condition in Theorem~\ref{thm:pairwise-order} can be removed when $n\geq3$ and $\ellim(d,n)=\infty$.
A finite set of Hermitian matrices admits a common-real basis if and only if it commutes with an antiunitary operator $\mathcal A$ satisfying $\mathcal A^2=I_d$~\cite{Dyson1962,Tener2008Algorithm,Uhlmann2016Antilinearity,WangGuo2026}, whereas an irreducible set in even dimension commuting with an antiunitary operator $\mathcal T$ satisfying $\mathcal T^2=-I_d$ has real trace words at every length yet admits no common-real basis~\cite{WangGuo2026}.
The following theorem shows that such all-order obstructions persist under pairwise realifiability, as proved in Appendix~\ref{app:thm4}.

\begin{theorem}\label{thm:pairwise-obstruction}
For $d\geq6$ with $n=3$ or $d\geq4$ with $n\geq4$, there exists a pairwise-realifiable set 
$\boldsymbol\rho=(\rho_1,\rho_2,\ldots,\rho_n)\in\D(\C^d)^n$ of pairwise distinct, positive-definite states such that $\operatorname{Im}\Delta_w(\boldsymbol\rho)=0$ for every nonempty word $w$, while $\boldsymbol\rho$ admits no common-real basis.
Consequently, by Theorem~\ref{thm:simp-exact-all}, every real linear combination of $\rho_1,\rho_2,\ldots,\rho_n$ has a repeated eigenvalue.
\end{theorem}

In the base cases $d_0=4$ with $n\geq4$ and $d_0=6$ with $n=3$, Theorem~\ref{thm:unconditional-exact} gives $\ellim(4,2)=9<\infty$ and $\ellim(6,2)=15<\infty$, so for a set on $\C^{d_0}$, the reality of all trace words automatically guarantees that every pair admits a common-real basis.
By lifting these base constructions to arbitrary dimensions $d>d_0$, both pairwise realifiability and the all-order obstruction are preserved.
Thus, every infinite-order case with $n\geq3$ in Table~\ref{tab:complete-phase-diagram} [Fig.~\ref{fig:completeness-landscape}(b)] persists under pairwise realifiability: for $n\geq3$, pairwise realifiability does not alter the finiteness boundary for Bargmann invariants.

\section{Conclusions}
\label{sec:conclusions}

We have completely determined the exact minimal orders for detecting set imaginarity of arbitrary mixed states via Bargmann invariants under the simple-spectrum condition and in all finite-order cases.
Both under the simple-spectrum condition and unconditionally in every finite-order case, the minimal order follows the universal linear law $3d-3$ for $d\geq3$.
This closes all previously open intervals for $d\geq5$ under the simple-spectrum condition, settles all five remaining finite-order cases, and reveals that reducible sets in the finite-order cases can already be decided by real trace words of length at most $3d-6$.

Taken together, these results establish a sharp dichotomy between generic sets of states and nongeneric degenerate or symmetric configurations.
For almost all sets of states, testing set imaginarity from the reality of trace words requires only linear word length $O(d)$, substantially reducing the state copies and maximal circuit width of cycle tests compared with the quadratic $O(d^2)$ bound for full unitary equivalence.
Once the simple-spectrum condition is dropped, however, antiunitary symmetry obstructions create a boundary between finite- and infinite-order cases.
Even if every pair is certified to be realifiable in advance, which under the simple-spectrum condition restricts the test to trace words with at least three distinct labels and minimal order in $[2d-1,3d-3]$ for $d\geq3$, all-order obstructions persist in every infinite-order case with $n\geq3$, showing that pairwise realifiability cannot circumvent this fundamental limitation.

Several open questions remain.
For pairwise-realifiable sets with $d\geq3$ and $n\geq3$ under the simple-spectrum condition, the exact minimal order within $[2d-1,3d-3]$ remains to be determined.
Beyond the minimal order, it is of direct experimental interest to minimize the total number of distinct Bargmann invariants required to certify a common-real basis.
In the infinite-order cases where $\ellim(d,n)=\infty$, one may ask what minimal additional unitary invariants, such as the real parts of trace words or spectral invariants, suffice to decide the existence of a common-real basis.
Finally, translating these exact reality criteria into noise-robust witnesses under finite measurement statistics remains open.

\begin{acknowledgments}
\sloppy
This work is supported by the Program for Science and Technology Development of Henan Province (No.~262102211108). Shao-Ming Fei acknowledges the financial support from the Specific Research Fund of the Innovation Platform for Academicians of Hainan Province.\par
\end{acknowledgments}

\clearpage
\appendix

\section{Proof of Theorem~\ref{thm:simp-exact-all} and some related matrix tools}
\label{app:thm1}

Since restricting density operators to invariant subspaces and taking real linear combinations produce general Hermitian matrices rather than normalized states, in the appendices we work with arbitrary finite sets of $d\times d$ Hermitian matrices $\boldsymbol H=(H_1,H_2,\ldots,H_n)$.
By replacing $\rho_j$ with $H_j$, we extend the definitions of a common-real basis in Eq.~\eqref{eq:set-realifiable} and the trace word in Eq.~\eqref{eq:bargmann-invariant} directly to $\boldsymbol H$, so that $\Delta_w(\boldsymbol H)=\Tr\bigl(w(\boldsymbol H)\bigr)$ for every nonempty word $w$.
Unitary invariance, cyclicity and reversal conjugation remain valid for any such set.

A subspace $\mathcal S\subseteq\C^d$ is called a \emph{common reducing subspace} if $H_j\mathcal S\subseteq\mathcal S$ and $H_j\mathcal S^\perp\subseteq\mathcal S^\perp$ for all $j$.
By Hermiticity, the first condition already implies the second.
The set $\boldsymbol H$ is \emph{irreducible} if it admits no nonzero proper common reducing subspace, and \emph{reducible} otherwise.
By induction on $d$, $\C^d$ decomposes orthogonally into common reducing subspaces $\C^d=\bigoplus_{\alpha=1}^k\mathcal B_\alpha$, called irreducible blocks, such that each restriction $\boldsymbol H|_{\mathcal B_\alpha}=(H_1|_{\mathcal B_\alpha},H_2|_{\mathcal B_\alpha},\ldots,H_n|_{\mathcal B_\alpha})$ is irreducible.
In this decomposition,
\[
\Delta_w(\boldsymbol H)=\sum_{\alpha=1}^k\Delta_w(\boldsymbol H|_{\mathcal B_\alpha})
\]
for every nonempty word $w$.

If each irreducible block $\mathcal B_\alpha$ admits a common-real basis, then the union of these mutually orthogonal bases forms a common-real basis on $\C^d$.
In the following, we first construct a common-real basis on the cyclic common reducing subspace generated by a unit vector $|v\rangle$, and then apply it to an irreducible block.
To express matrix elements as traces, we use a rank-one orthogonal projection $P=|v\rangle\langle v|$ with $\langle v|v\rangle=1$ via the identity $\langle v|X|v\rangle=\Tr(PX)$.
We have the following lemma.

\begin{lemma}\label{lem:rankone}
Let $\boldsymbol H=(H_1,H_2,\ldots,H_n)$ be Hermitian matrices on $\C^d$, and let $P=|v\rangle\langle v|$ with $\langle v|v\rangle=1$ be a rank-one orthogonal projection expressible as a real linear combination of words in $H_1,H_2,\ldots,H_n$ of length at most $r\in\mathbb N_0$, with the empty word representing $I_d$.
Set
\[
\mathcal H_v=\operatorname{span}_{\C}\{w(\boldsymbol H)|v\rangle:|w|\geq0\},\qquad m=\dim\mathcal H_v.
\]
Then $\mathcal H_v$ is a common reducing subspace of $\boldsymbol H$ with $m\geq1$.
If $\Delta_w(\boldsymbol H)\in\R$ for every $w\in\mathcal W_{r+2m-2}^{(n)}$, then $\boldsymbol H|_{\mathcal H_v}$ admits a common-real basis.
\end{lemma}

\begin{proof}
Since $|v\rangle=I_d|v\rangle\in\mathcal H_v$ and $H_j\bigl(w(\boldsymbol H)|v\rangle\bigr)\in\mathcal H_v$ for all $w$ and $j$, it follows from Hermiticity that $\mathcal H_v$ is a common reducing subspace with $m\geq1$.
If $m=1$, then $\mathcal H_v=\operatorname{span}_{\C}\{|v\rangle\}$ and $\langle v|H_j|v\rangle\in\R$ for all $j$, so $\{|v\rangle\}$ is already a common-real basis on $\mathcal H_v$.

Assume now that $m\geq2$. For each $k\in\mathbb N_0$, define
\[
\mathcal V_k=\operatorname{span}_{\C}\bigl\{w(\boldsymbol H)|v\rangle:|w|\leq k\bigr\},
\qquad
\mathcal V_{k+1}=\mathcal V_k+\sum_{j=1}^n H_j\mathcal V_k,
\]
where $\dim\mathcal V_0=1$.
Note that once $\mathcal V_{k+1}=\mathcal V_k$, the subspace $\mathcal V_k$ contains $|v\rangle$ and is invariant under every $H_j$, which implies $\mathcal V_k=\mathcal H_v$.
Before reaching $\mathcal H_v$, the dimension increases by at least one at each step, so $\dim\mathcal V_k\geq\min(m,k+1)$.
In particular, $\mathcal V_{m-1}=\mathcal H_v$ and $\dim\mathcal V_{m-2}\geq m-1$.

Next, we choose linearly independent vectors $w(\boldsymbol H)|v\rangle$ in order of nondecreasing word length to form a basis $\{|u_i\rangle\}_{i=1}^m$ of $\mathcal H_v$ with $|u_i\rangle=w_i(\boldsymbol H)|v\rangle$, where $|w_1|=0$, $|w_i|\geq1$ for $i\geq2$, at most one $w_i$ has length $m-1$ and all the remaining $w_i$ have length at most $m-2$.
Thus, for any $i\neq k$, we have
\[
1\leq |w_i|+|w_k|\leq (m-1)+(m-2)=2m-3.
\]

Let $W_i=w_i(\boldsymbol H)$.
Using the identity $\langle v|X|v\rangle=\Tr(PX)$, we obtain for all $i\neq k$ and $j\in\{1,2,\ldots,n\}$,
\begin{align*}
\langle u_i|u_k\rangle&=\langle v|W_i^\dagger W_k|v\rangle=\Tr(PW_i^\dagger W_k),\\
\langle u_i|H_j|u_k\rangle&=\langle v|W_i^\dagger H_j W_k|v\rangle=\Tr(PW_i^\dagger H_j W_k).
\end{align*}
By Hermiticity, $W_i^\dagger=w_i^{\mathrm{rev}}(\boldsymbol H)$ corresponds to the reversed word of length $|w_i|$.
When we expand $P$, the quantities $\langle u_i|u_k\rangle$ and $\langle u_i|H_j|u_k\rangle$ become real linear combinations of trace words of length at most $r+2m-3$ and $r+2m-2$, respectively.
Note that any constant term $c_0 I_d$ ($c_0\in\R$) in $P$ still produces nonempty words because $|w_i|+|w_k|\geq1$.
All these trace words are real by assumption, while the diagonal entries $\langle u_i|u_i\rangle$ and $\langle u_i|H_j|u_i\rangle$ are real by Hermiticity.

Since all the inner products among $|u_1\rangle,|u_2\rangle,\ldots,|u_m\rangle$ are real, the Gram-Schmidt orthonormalization involves only real coefficients and yields an orthonormal basis $\{|e_a\rangle\}_{a=1}^m$ of $\mathcal H_v$ in $\operatorname{span}_{\R}\{|u_i\rangle\}_{i=1}^m$.
Hence, every matrix element $\langle e_a|H_j|e_b\rangle$ is a real linear combination of the real numbers $\langle u_i|H_j|u_k\rangle$ and is therefore real.
\end{proof}

To obtain such a low-degree rank-one projection, suppose that a real linear combination $T=\sum_{j=1}^n x_j H_j$ on $\C^d$ with $d\geq2$ has a simple eigenvalue $\lambda$ and distinct eigenvalue set $\Lambda$ satisfying $|\Lambda|\geq2$.
The orthogonal projection onto the $\lambda$-eigenspace is
\begin{equation}
\label{eq:simple-eigenvalue-projector}
P_\lambda=\prod_{\kappa\in\Lambda\setminus\{\lambda\}}\frac{T-\kappa I_d}{\lambda-\kappa},
\end{equation}
which expresses $P_\lambda$ as a real linear combination of words of length at most $r=|\Lambda|-1\leq d-1$, including $I_d$.
This leads to the following block-peeling lemma.

\begin{lemma}\label{lem:block-peeling}
Let $\boldsymbol H=(H_1,H_2,\ldots,H_n)$ be Hermitian matrices on $\C^d$ with $d\geq2$, and let $\mathcal B\subseteq\C^d$ be an $m$-dimensional irreducible common reducing subspace of $\boldsymbol H$.
Suppose that a real linear combination $T=\sum_{j=1}^n x_j H_j$ has distinct eigenvalue set $\Lambda$ on $\C^d$ and a simple eigenvalue $\lambda\in\Lambda$ whose eigenspace lies in $\mathcal B$.
If $\Delta_w(\boldsymbol H)\in\R$ for all $w\in\mathcal W_L^{(n)}$ with
\begin{equation}
\label{eq:block-peeling-budget}
L\geq |\Lambda|-1+2m-2,
\end{equation}
then $\boldsymbol H|_{\mathcal B}$ admits a common-real basis and $\Delta_w(\boldsymbol H|_{\mathcal B^\perp})\in\R$ for all $w\in\mathcal W_L^{(n)}$.
In particular, if $\boldsymbol H$ is irreducible on $\C^d$ and some real linear combination has a simple eigenvalue, then $\Delta_w(\boldsymbol H)\in\R$ for all $w\in\mathcal W_{3d-3}^{(n)}$ implies that $\boldsymbol H$ admits a common-real basis.
\end{lemma}

\begin{proof}
Let $|v\rangle\in\mathcal B$ be a unit $\lambda$-eigenvector of $T$.
By Eq.~\eqref{eq:simple-eigenvalue-projector}, $P_\lambda=|v\rangle\langle v|$ is a real linear combination of words of length at most $r=|\Lambda|-1$.
Since $\mathcal H_v\subseteq\mathcal B$ is a nonzero common reducing subspace, the irreducibility of $\boldsymbol H|_{\mathcal B}$ implies $\mathcal H_v=\mathcal B$ and $\dim\mathcal H_v=m$.
Because $r+2m-2\leq L$, Lemma~\ref{lem:rankone} gives a common-real basis for $\boldsymbol H|_{\mathcal B}$.
Hence, $\Delta_w(\boldsymbol H|_{\mathcal B})\in\R$ for every nonempty word $w$, and therefore
\[
\Delta_w(\boldsymbol H|_{\mathcal B^\perp})=\Delta_w(\boldsymbol H)-\Delta_w(\boldsymbol H|_{\mathcal B})\in\R
\qquad\bigl(\forall\, w\in\mathcal W_L^{(n)}\bigr).
\]
When $\boldsymbol H$ is irreducible on $\C^d$, we have $m=d$ and $|\Lambda|\leq d$, so that $|\Lambda|-1+2d-2\leq 3d-3$.
\end{proof}

Lemma~\ref{lem:block-peeling} settles any irreducible block admitting a simple eigenvalue.
In dimension $2$, the Pauli representation yields a stronger unconditional criterion together with an explicit triple-trace formula, both of which will be used in the proofs below.

\begin{lemma}\label{lem:two-dim}
Let $\boldsymbol H=(H_1,H_2,\ldots,H_n)$ be $2\times2$ Hermitian matrices written in the Pauli basis as $H_j=c_j I_2+\boldsymbol v_j\cdot\boldsymbol\sigma$, where $c_j\in\R$, $\boldsymbol v_j\in\R^3$ and $\boldsymbol\sigma=(\sigma_x,\sigma_y,\sigma_z)$ are the Pauli matrices.
Then:
\begin{enumerate}[label=(\roman*),leftmargin=*]
\item for all $i,j,k\in\{1,2,\ldots,n\}$,
\begin{equation}
\label{eq:pauli-triple-trace}
\operatorname{Im}\Tr(H_i H_j H_k)=2\det(\boldsymbol v_i,\boldsymbol v_j,\boldsymbol v_k);
\end{equation}
\item $\boldsymbol H$ admits a common-real basis if and only if the Pauli vectors $\{\boldsymbol v_j\}_{j=1}^n$ lie in a common plane through the origin;
\item for $n=2$, $\boldsymbol H$ always admits a common-real basis, whereas for $n\geq3$, $\Delta_w(\boldsymbol H)\in\R$ for all $w\in\mathcal W_3^{(n)}$ guarantees a common-real basis.
\end{enumerate}
In particular, for density operators, where $c_j=1/2$ and $2\boldsymbol v_j$ are the standard Bloch vectors, this gives $\ellim(2,2)=0$ and $\ellim(2,n)\leq3$ for $n\geq3$~\cite{LiWagnerZhang2026}.
\end{lemma}

\begin{proof}
By directly expanding the triple product of $H_j=c_j I_2+\boldsymbol v_j\cdot\boldsymbol\sigma$, we obtain Eq.~\eqref{eq:pauli-triple-trace}.
Under a unitary transformation $H_j\mapsto UH_j U^\dagger$ with $U\in SU(2)$, the Pauli vectors undergo a rotation in $SO(3)$, while $UH_j U^\dagger\in\operatorname{Sym}_2(\R)$ holds if and only if the rotated vectors lie in the $xz$-plane.
Hence, $\boldsymbol H$ admits a common-real basis if and only if $\{\boldsymbol v_j\}_{j=1}^n$ lie in a common plane through the origin, as in the qubit-state analysis of Ref.~\cite{LiWagnerZhang2026}.
Clearly, any two vectors always lie in a common plane through the origin.
For $n\geq3$, if $\Delta_w(\boldsymbol H)\in\R$ for all $w\in\mathcal W_3^{(n)}$, then Eq.~\eqref{eq:pauli-triple-trace} gives $\det(\boldsymbol v_i,\boldsymbol v_j,\boldsymbol v_k)=0$ for all $i,j,k$, so the vectors lie in a common plane through the origin.
\end{proof}

Next, we consider the matching lower bounds.
To convert Hermitian constructions into positive-definite density operators, we use the following affine normalization.

\begin{lemma}\label{lem:affine}
Let $\boldsymbol H=(H_1,H_2,\ldots,H_n)$ be Hermitian matrices on $\C^d$, and choose $c_1,c_2,\ldots,c_n\in\R$ such that each $H_j+c_j I_d$ is positive definite.
Set
\[
\rho_j=\frac{H_j+c_j I_d}{\Tr(H_j+c_j I_d)},\qquad j=1,2,\ldots,n.
\]
Then $\boldsymbol\rho=(\rho_1,\rho_2,\ldots,\rho_n)$ consists of positive-definite density operators, and:
\begin{enumerate}[label=(\roman*),leftmargin=*]
\item for every $L\in\mathbb N_0$, $\Delta_w(\boldsymbol H)\in\R$ for all $w\in\mathcal W_L^{(n)}$ if and only if $\Delta_w(\boldsymbol\rho)\in\R$ for all $w\in\mathcal W_L^{(n)}$;
\item $\boldsymbol H$ admits a common-real basis if and only if $\boldsymbol\rho$ does;
\item $\operatorname{span}_{\R}\{H_1,H_2,\ldots,H_n\}$ contains a Hermitian matrix with simple spectrum if and only if $\boldsymbol\rho\in\D_{d,n}^{\mathrm{simp}}$.
\end{enumerate}
\end{lemma}

\begin{proof}
Set $t_j=\Tr(H_j+c_j I_d)>0$, so that $H_j=t_j\rho_j-c_j I_d$.
(i) Each $H_j$ is a real linear combination of $\rho_j$ and $I_d$, and conversely.
Thus, any word of length at most $L$ in one set expands into a real linear combination of words of length at most $L$ in the other together with a real multiple of $I_d$, whose trace is $d\in\R$.
(ii) Since $t_j>0$ and $c_j\in\R$, $H_j$ is real in a given orthonormal basis if and only if $\rho_j$ is real in that basis.
(iii) For any real linear combination, we have
\[
\sum_{j=1}^n x_j H_j=\sum_{j=1}^n(x_j t_j)\rho_j-\left(\sum_{j=1}^n x_j c_j\right)I_d.
\]
Since $t_j>0$, the map $(x_1,x_2,\ldots,x_n)\mapsto(x_1 t_1,x_2 t_2,\ldots,x_n t_n)$ is a bijection on $\R^n$, and shifting by a real multiple of $I_d$ leaves all eigenvalue multiplicities unchanged.
\end{proof}

Using Lemmas~\ref{lem:two-dim} and~\ref{lem:affine}, we construct explicit positive-definite sets that establish the lower bounds in Theorem~\ref{thm:simp-exact-all}.

\begin{lemma}\label{lem:lowbounds}
There exist pairwise distinct, positive-definite states in $\D_{d,n}^{\mathrm{simp}}$ witnessing the following lower bounds:
\begin{enumerate}[label=(\roman*),leftmargin=*]
\item for $d=2$ and $n\geq3$, all trace words of length at most $2$ are real, while some word of length $3$ has nonreal trace;
\item for $d\geq3$ and $n\geq2$, all trace words of length at most $3d-4$ are real, while some word of length $3d-3$ has nonreal trace.
\end{enumerate}
\end{lemma}

\begin{proof}
\proofstepinline{Case 1.}
For $d=2$ and $n\geq3$, define the qubit states
\[
\rho_1=\frac{1}{2} I_2+\frac{1}{4}\sigma_x,\qquad
\rho_2=\frac{1}{2} I_2+\frac{1}{4}\sigma_y,\qquad
\rho_3=\frac{1}{2} I_2+\frac{1}{4}\sigma_z,
\]
and for $n\geq4$, set $\rho_k=(1-s_k)\rho_1+s_k\rho_2$ for $k=4,5,\ldots,n$ with distinct $s_4,s_5,\ldots,s_n\in(0,1)$.
Then $\rho_1$ has simple spectrum and the Pauli vectors of $\rho_1,\rho_2,\ldots,\rho_n$ are distinct with norm at most $1/4<1/2$, so $\boldsymbol\rho\in\D_{2,n}^{\mathrm{simp}}$ consists of pairwise distinct, positive-definite states.
Every word of length at most two is cyclically equivalent to its reverse and has real trace, whereas Eq.~\eqref{eq:pauli-triple-trace} gives
\[
\operatorname{Im}\Tr(\rho_1\rho_2\rho_3)=2\left(\frac{1}{4}\right)^3=\frac{1}{32}\neq0.
\]

\proofstep{Case 2.}
For $d=3$ and $n=2$, note first that up to swapping the two operators and cyclic shifts, any binary product in $(\rho_1,\rho_2)$ in which one factor appears at most twice takes one of the forms $\rho_1^p$ with $p\geq1$, $\rho_1^p\rho_2$ or $\rho_1^p\rho_2\rho_1^q\rho_2$ with $p,q\geq0$, each cyclically equivalent to its reverse and hence having real trace.
Since every binary word of length at most five contains one label at most twice, all binary trace words of length at most five are real.
For the qutrit pair $(\rho_1,\rho_2)$ in Eq.~\eqref{eq:qutrit-fullrank-example}, $\rho_1$ is positive definite with simple spectrum and $\rho_1\neq\rho_2$.
Moreover, $\rho_2$ is positive definite by Gershgorin's circle theorem, since the off-diagonal row sums of $12\rho_2$, namely $\sqrt2+1$, $\sqrt2+1$ and $2$, are strictly smaller than its diagonal entries $3$, $4$ and $5$.
For any real diagonal $A=\operatorname{diag}(a_1,a_2,a_3)$ and Hermitian $B=(b_{ij})$, we expand $\Tr(A^2BAB^2)$ in the eigenbasis of $A$; all repeated-index terms are real, leaving only the two opposite cycles $(1,2,3)$ and $(1,3,2)$, which yields
\[
\operatorname{Im}\Tr(A^2BAB^2)=(a_1-a_2)(a_1-a_3)(a_2-a_3)\operatorname{Im}(b_{12}b_{23}b_{31}).
\]
Setting $A=\rho_1$ and $B=\rho_2$ for the length-$6$ word $w_*$ with $w_*(\rho_1,\rho_2)=\rho_1^2\rho_2\rho_1\rho_2^2$, we obtain
\[
\operatorname{Im}\Delta_{w_*}(\rho_1,\rho_2)=\operatorname{Im}\Tr(\rho_1^2\rho_2\rho_1\rho_2^2)=-\frac{1}{108}\frac{1}{1728}=-\frac{1}{186624}\neq0.
\]

\proofstep{Case 3.}
For $d\geq4$ and $n=2$, set $A=\operatorname{diag}(1,2,\ldots,d)$.
Any $\Phi\in\C^{d\times2}$ with $\Phi^\dagger\Phi=I_2$ defines a rank-two orthogonal projection $P=\Phi\Phi^\dagger$, and in the orthonormal columns of $\Phi$ the compression $PA^pP$ is represented by $M_p=\Phi^\dagger A^p\Phi$.
We construct $\Phi$ such that
\begin{equation}
\label{eq:compressed-moment-target}
M_p\in\R I_2\quad(0\leq p<d-3),\qquad
\operatorname{Im}\Tr(M_{d-3}M_{d-2}M_{d-1})\neq0.
\end{equation}

Let $\boldsymbol e_1,\boldsymbol e_2,\boldsymbol e_3$ be the standard basis of $\R^3$, and consider the linear system in $\boldsymbol\xi_1,\boldsymbol\xi_2,\ldots,\boldsymbol\xi_d\in\R^3$,
\begin{equation}
\label{eq:prescribed-vector-moments}
\boldsymbol m_p=\sum_{j=1}^d j^p\boldsymbol\xi_j=
\begin{cases}
0,& 0\leq p<d-3,\\
\boldsymbol e_{p-d+4},& d-3\leq p\leq d-1.
\end{cases}
\end{equation}
Coordinatewise, the coefficient matrix with entries $j^p$ ($0\leq p\leq d-1$, $1\leq j\leq d$) is an invertible Vandermonde matrix, so a unique solution exists.
Since $d\geq4$, the $p=0$ equation gives $\boldsymbol m_0=\sum_{j=1}^d\boldsymbol\xi_j=0$, while the equations for $p\geq d-3$ imply $s_0=\sum_{j=1}^d\|\boldsymbol\xi_j\|>0$.
Define the $2\times2$ positive-semidefinite matrices of rank at most one,
\[
E_j=\frac{\|\boldsymbol\xi_j\|I_2+\boldsymbol\xi_j\cdot\boldsymbol\sigma}{s_0},\qquad j=1,2,\ldots,d,
\]
which satisfy $\sum_{j=1}^d E_j=I_2$.
We write $E_j=\phi_j\phi_j^\dagger$ with $\phi_j\in\C^2$ and form the matrix $\Phi\in\C^{d\times2}$ with rows $\phi_j^\dagger$.
Then $\Phi^\dagger\Phi=\sum_{j=1}^d E_j=I_2$ and
\[
M_p=\sum_{j=1}^d j^p E_j=\frac{s_p I_2+\boldsymbol m_p\cdot\boldsymbol\sigma}{s_0},
\qquad s_p=\sum_{j=1}^d j^p\|\boldsymbol\xi_j\|.
\]
By Eq.~\eqref{eq:prescribed-vector-moments}, $M_p=(s_p/s_0)I_2$ is scalar for $0\leq p<d-3$, whereas $M_{d-3}$, $M_{d-2}$ and $M_{d-1}$ have Pauli vectors $\boldsymbol e_1/s_0$, $\boldsymbol e_2/s_0$ and $\boldsymbol e_3/s_0$, respectively.
From Eq.~\eqref{eq:pauli-triple-trace}, we obtain
\[
\operatorname{Im}\Tr(A^{d-3}PA^{d-2}PA^{d-1}P)=\operatorname{Im}\Tr(M_{d-3}M_{d-2}M_{d-1})=\frac{2}{s_0^3}\neq0,
\]
which confirms Eq.~\eqref{eq:compressed-moment-target}.

Any binary word in $(A,P)$ without $P$ has real trace, while by cyclicity one with $q\geq1$ factors of $P$ takes the form $A^{p_1}PA^{p_2}P\cdots A^{p_q}P$ with $p_j\geq0$, having length $q+\sum_{j=1}^q p_j$ and trace $\Tr(M_{p_1}M_{p_2}\cdots M_{p_q})$.
Every nonscalar $M_p$ has $p\geq d-3$, so a product containing at least three distinct nonscalar factors must involve three distinct exponents $p\geq d-3$ and thus requires length at least $3+(d-3)+(d-2)+(d-1)=3d-3$.
Hence, for every word with $q\geq1$ factors of $P$ and length at most $3d-4$, pulling out all scalar factors reduces its trace to a real multiple of $\Tr(I_2)=2$ or of a trace word in one or two $2\times2$ Hermitian matrices, which is real by Hermiticity or Lemma~\ref{lem:two-dim}(iii).
By contrast, the length-$(3d-3)$ word $w_*$ with $w_*(A,P)=A^{d-3}PA^{d-2}PA^{d-1}P$ has nonreal trace.

We next apply Lemma~\ref{lem:affine} with $c_1=0$ and $c_2=1$, giving
\begin{equation}
\label{eq:highdim-lower-bound-states}
\rho_1=\frac{2A}{d(d+1)},\qquad \rho_2=\frac{P+I_d}{d+2}.
\end{equation}
The pair $(\rho_1,\rho_2)\in\D_{d,2}^{\mathrm{simp}}$ in Eq.~\eqref{eq:highdim-lower-bound-states} consists of positive-definite states, where $\rho_1$ has simple spectrum and all trace words of length at most $3d-4$ are real.
When we expand $\Delta_{w_*}(\rho_1,\rho_2)=\Tr(\rho_1^{d-3}\rho_2\rho_1^{d-2}\rho_2\rho_1^{d-1}\rho_2)$, every term that picks $I_d$ from at least one factor $\rho_2$ has length at most $3d-4$ in $(A,P)$ and thus has real trace.
This leaves
\[
\operatorname{Im}\Delta_{w_*}(\rho_1,\rho_2)=\frac{2^{3d-5}}{s_0^3[d(d+1)]^{3d-6}(d+2)^3}\neq0,
\]
which also implies $\rho_1\neq\rho_2$.

\proofstep{Case 4.}
For $d\geq3$ and $n\geq3$, let $(\rho_1,\rho_2)$ and $w_*$ be the pair and length-$(3d-3)$ word from Case~2 or Case~3, so $\rho_1\neq\rho_2$.
Choose distinct $s_3,s_4,\ldots,s_n\in(0,1)$ and set $\rho_k=(1-s_k)\rho_1+s_k\rho_2$ for $k=3,4,\ldots,n$.
Then $\boldsymbol\rho\in\D_{d,n}^{\mathrm{simp}}$ consists of pairwise distinct, positive-definite states.
By multilinearity, every $\Delta_w(\boldsymbol\rho)$ with $w\in\mathcal W_{3d-4}^{(n)}$ expands as a real linear combination of binary trace words of $(\rho_1,\rho_2)$ of the same length and is therefore real, whereas $\operatorname{Im}\Delta_{w_*}(\boldsymbol\rho)=\operatorname{Im}\Delta_{w_*}(\rho_1,\rho_2)\neq0$.
\end{proof}

We are now ready to prove Theorem~\ref{thm:simp-exact-all}.

\begin{proof}[Proof of Theorem~\ref{thm:simp-exact-all}]
For necessity in Eq.~\eqref{eq:simp-criterion-all}, if $U\rho_j U^\dagger\in\operatorname{Sym}_d(\R)$ for all $j$, then unitary invariance of the trace gives $\Delta_w(\boldsymbol\rho)\in\R$ for every nonempty word $w$.

For sufficiency when $d\geq3$, suppose that $\boldsymbol\rho\in\D_{d,n}^{\mathrm{simp}}$ satisfies $\Delta_w(\boldsymbol\rho)\in\R$ for all $w\in\mathcal W_{3d-3}^{(n)}$.
Choose a real linear combination $T=\sum_{j=1}^n x_j\rho_j$ with simple spectrum $\Lambda$ of cardinality $|\Lambda|=d$, and decompose $\C^d=\bigoplus_{\alpha=1}^k\mathcal B_\alpha$ into irreducible blocks of $\boldsymbol\rho$ of dimensions $m_\alpha\in[1,d]$.
Since each block $\mathcal B_\alpha$ is $T$-invariant, it contains the eigenspace of some simple eigenvalue $\lambda_\alpha\in\Lambda$.
Because $|\Lambda|=d$ and $3d-3\geq(d-1)+2m_\alpha-2$ satisfies Eq.~\eqref{eq:block-peeling-budget}, Lemma~\ref{lem:block-peeling} yields a common-real basis on each irreducible block $\mathcal B_\alpha$.
The union of these mutually orthogonal bases forms a common-real basis for $\boldsymbol\rho$, proving sufficiency in Eq.~\eqref{eq:simp-criterion-all} and $\ellim^{\mathrm{simp}}(d,n)\leq3d-3$.

Finally, since $\D_{2,n}^{\mathrm{simp}}\subset\D(\C^2)^n$, Lemma~\ref{lem:two-dim} gives $\ellim^{\mathrm{simp}}(2,2)=0$ and $\ellim^{\mathrm{simp}}(2,n)\leq3$ for $n\geq3$.
Together with the upper bound $\ellim^{\mathrm{simp}}(d,n)\leq3d-3$ for $d\geq3$ and the matching lower bounds in Lemma~\ref{lem:lowbounds}, we obtain
\[
\ellim^{\mathrm{simp}}(2,n)=3\quad(n\geq3),\qquad
\ellim(d,n)\geq\ellim^{\mathrm{simp}}(d,n)=3d-3\quad(d\geq3,\ n\geq2),
\]
which establishes Eq.~\eqref{eq:ell-im-simp-exact} and the general lower bound $\ellim(d,n)\geq3d-3$ for all $d\geq3$ and $n\geq2$.
\end{proof}

\section{Proof of Theorem~\ref{thm:unconditional-exact} and structural consequences}
\label{app:thm2}

We prove Theorem~\ref{thm:unconditional-exact} by induction on $d$.
By Lemma~\ref{lem:block-peeling}, for any irreducible Hermitian set on $\C^d$ with $d\geq3$, if some real linear combination has a simple eigenvalue, then the reality of all trace words of length at most $3d-3$ suffices to guarantee a common-real basis.
Using Shapiro's cubic theorem for matrix pairs~\cite{Shapiro1982Cubic} and the dimension formula for irreducible complex Clifford modules~\cite{AtiyahBottShapiro1964}, we first show that every irreducible set in the finite-order cases with $d\geq3$ automatically satisfies this spectral condition.

\begin{lemma}\label{lem:spectral-choice}
Let $\boldsymbol H=(H_1,H_2,\ldots,H_n)$ be an irreducible set of $d\times d$ Hermitian matrices.
\begin{enumerate}[label=(\roman*),leftmargin=*]
\item If $n=2$ and $3\leq d\leq7$, then some real linear combination $x_1 H_1+x_2 H_2$ has at least one simple eigenvalue; moreover, for $d\in\{3,4\}$, some real linear combination has simple spectrum.
\item If $n\geq2$ is arbitrary and $d\in\{3,5\}$, then some real linear combination $\sum_{j=1}^n x_j H_j$ has at least one simple eigenvalue; moreover, for $d=3$, some real linear combination has simple spectrum.
\item If $n=3$ and $d=4$, then some real linear combination $\sum_{j=1}^3 x_j H_j$ has at least one simple eigenvalue.
\end{enumerate}
\end{lemma}

\begin{proof}
For an irreducible Hermitian set $\boldsymbol H=(H_1,H_2,\ldots,H_n)$ on $\C^d$ with $d\geq3$, set $T(\boldsymbol x)=\sum_{j=1}^n x_j H_j$ for $\boldsymbol x\in\R^n$.
In the polynomial ring $\C[x_1,x_2,\ldots,x_n,\lambda]$, factor its characteristic polynomial into distinct irreducible factors that are monic in $\lambda$,
\[
\chi(\boldsymbol x,\lambda)=\det\bigl(\lambda I_d-T(\boldsymbol x)\bigr)=\prod_{\alpha=1}^q f_\alpha(\boldsymbol x,\lambda)^{k_\alpha},\qquad
\mu(\boldsymbol x,\lambda)=\prod_{\alpha=1}^q f_\alpha(\boldsymbol x,\lambda),
\]
where $d_\alpha=\deg_\lambda f_\alpha\geq1$, $s=\deg_\lambda \mu=\sum_{\alpha=1}^q d_\alpha$ and $\sum_{\alpha=1}^q k_\alpha d_\alpha=d$.
Since $\chi(\boldsymbol x,\lambda)$ is homogeneous of total degree $d$ in $(\boldsymbol x,\lambda)$, each $f_\alpha(\boldsymbol x,\lambda)$ is homogeneous of total degree $d_\alpha$ by unique factorization.

Because each $f_\alpha$ is monic in $\lambda$, Gauss's lemma implies that the factors $f_\alpha$ remain irreducible and pairwise coprime over the rational function field $\C(x_1,x_2,\ldots,x_n)$; in characteristic zero they are also separable, so $\mu(\boldsymbol x,\lambda)$ is square-free and its discriminant $\disc_\lambda(\mu)(\boldsymbol x)$ is a nonzero polynomial in $\boldsymbol x$.
Choose $\boldsymbol x_0\in\R^n$ with $\disc_\lambda(\mu)(\boldsymbol x_0)\neq0$.
Then $T(\boldsymbol x_0)$ has exactly $s$ distinct eigenvalues, and each root of $f_\alpha(\boldsymbol x_0,\lambda)$ appears with exact multiplicity $k_\alpha$ in $\chi(\boldsymbol x_0,\lambda)$.
In particular, $T(\boldsymbol x_0)$ has a simple eigenvalue if some $k_\alpha=1$, and simple spectrum if every $k_\alpha=1$.
On the other hand,
\begin{alignat*}{2}
\text{if some } k_\alpha\geq2,&\quad d=\sum_{\alpha=1}^q k_\alpha d_\alpha\geq s+1, &&\quad \text{so } s\leq d-1,\\*
\text{if every } k_\alpha\geq2,&\quad d=\sum_{\alpha=1}^q k_\alpha d_\alpha\geq 2s, &&\quad \text{so } s\leq\lfloor d/2\rfloor,
\end{alignat*}
where $\lfloor x\rfloor$ denotes the greatest integer not exceeding $x$.

For every $\boldsymbol x\in\R^n$, $T(\boldsymbol x)$ is Hermitian and thus diagonalizable with all eigenvalues among the roots of $\mu(\boldsymbol x,\lambda)$, so $\mu(\boldsymbol x,T(\boldsymbol x))=0$ identically as a polynomial matrix.
To handle the cubic case $s=3$ below, we also verify that $\mu(\boldsymbol x,\lambda)$ is the minimal polynomial of $T(\boldsymbol x)$ over $\C(x_1,x_2,\ldots,x_n)$.
Indeed, $I_d,T(\boldsymbol x_0),\ldots,T(\boldsymbol x_0)^{s-1}$ are linearly independent over $\C$, because no nonzero polynomial of degree less than $s$ vanishes at all $s$ distinct eigenvalues of $T(\boldsymbol x_0)$.
Place the vectorized matrices $I_d,T(\boldsymbol x),\ldots,T(\boldsymbol x)^{s-1}$ as the columns of a $d^2\times s$ polynomial matrix.
Because the columns are linearly independent at $\boldsymbol x_0$, this matrix has an $s\times s$ minor that is nonzero at $\boldsymbol x_0$ and hence nonzero in $\C(x_1,x_2,\ldots,x_n)$.
Thus $I_d,T(\boldsymbol x),\ldots,T(\boldsymbol x)^{s-1}$ are linearly independent over $\C(x_1,x_2,\ldots,x_n)$.
Since $\mu(\boldsymbol x,\lambda)$ is monic of degree $s$ and annihilates $T(\boldsymbol x)$, no nonzero annihilating polynomial over $\C(x_1,x_2,\ldots,x_n)$ can have smaller degree, establishing minimality.

Next, consider the case $s\leq2$, and suppose first that $\mu(\boldsymbol x,\lambda)$ splits into linear factors.
If $s=1$, write $\mu(\boldsymbol x,\lambda)=\lambda-\ell(\boldsymbol x)$; diagonalizability then implies $T(\boldsymbol x)=\ell(\boldsymbol x)I_d$ for all $\boldsymbol x\in\R^n$, so every $H_j$ is scalar, contradicting irreducibility on $\C^d$ for $d\geq3$.

If $s=2$, write
\[
\mu(\boldsymbol x,\lambda)=\bigl(\lambda-\ell_1(\boldsymbol x)\bigr)\bigl(\lambda-\ell_2(\boldsymbol x)\bigr),\qquad \ell_1\neq\ell_2.
\]
Since $\ell_1(\boldsymbol x)$ and $\ell_2(\boldsymbol x)$ are eigenvalues of the Hermitian matrix $T(\boldsymbol x)$ for every $\boldsymbol x\in\R^n$, both $\ell_1$ and $\ell_2$ are real linear forms on $\R^n$, so $W=\ker(\ell_1-\ell_2)\subset\R^n$ is a real hyperplane.
On $W$, the matrix $T(\boldsymbol x)$ is Hermitian with unique eigenvalue $\ell_1(\boldsymbol x)$, so $T(\boldsymbol x)=\ell_1(\boldsymbol x)I_d$.
Choose $\boldsymbol v\in\R^n\setminus W$, so that $\R^n=W\oplus\R\boldsymbol v$ and every $H_j$ lies in $\operatorname{span}_{\R}\{I_d,T(\boldsymbol v)\}$.
Then $H_1,H_2,\ldots,H_n$ commute pairwise and $\boldsymbol H$ is reducible.

It remains to consider an irreducible quadratic $\mu(\boldsymbol x,\lambda)$,
\[
\mu(\boldsymbol x,\lambda)=\lambda^2-2\ell(\boldsymbol x)\lambda+g(\boldsymbol x),\qquad
\chi(\boldsymbol x,\lambda)=\mu(\boldsymbol x,\lambda)^{k_1}.
\]
In this case $d=2k_1$ is even.
Comparing the $\lambda^{d-1}$ coefficients of $\chi(\boldsymbol x,\lambda)=\det\bigl(\lambda I_d-T(\boldsymbol x)\bigr)$ and $\mu(\boldsymbol x,\lambda)^{k_1}$ gives $-2k_1\ell(\boldsymbol x)=-\Tr T(\boldsymbol x)$, so $\ell(\boldsymbol x)=\Tr T(\boldsymbol x)/d$.
Define the traceless matrices
\[
\widetilde H_j=H_j-\frac{\Tr H_j}{d}I_d,\qquad
\widetilde T(\boldsymbol x)=\sum_{j=1}^n x_j\widetilde H_j=T(\boldsymbol x)-\ell(\boldsymbol x)I_d.
\]
Rewriting $\mu(\boldsymbol x,T(\boldsymbol x))=0$ as $\bigl(T(\boldsymbol x)-\ell(\boldsymbol x)I_d\bigr)^2=\bigl(\ell(\boldsymbol x)^2-g(\boldsymbol x)\bigr)I_d$, we obtain $\widetilde T(\boldsymbol x)^2=Q(\boldsymbol x)I_d$ with
\[
Q(\boldsymbol x)=\ell(\boldsymbol x)^2-g(\boldsymbol x)=\frac{1}{d}\Tr\bigl(\widetilde T(\boldsymbol x)^2\bigr)\geq0.
\]
Since $Q$ is a positive semidefinite real quadratic form, an invertible real linear change of variables brings it to $\sum_{a=1}^p y_a^2$ with $p\leq n$.
Writing $\widetilde T(\boldsymbol x)=\sum_{a=1}^n y_a\Gamma_a$ with Hermitian matrices $\Gamma_a$, we expand $\widetilde T(\boldsymbol x)^2=\bigl(\sum_{a=1}^p y_a^2\bigr)I_d$ as
\[
\sum_{a=1}^n y_a^2\Gamma_a^2+\sum_{1\leq a<b\leq n}y_a y_b(\Gamma_a\Gamma_b+\Gamma_b\Gamma_a)
=\left(\sum_{a=1}^p y_a^2\right)I_d.
\]
Comparing the coefficients of $y_a^2$ and $y_a y_b$ gives $\Gamma_a^2=0$ for $a>p$, and hence $\Gamma_a=0$ by Hermiticity, while the $p$ remaining matrices satisfy
\[
\Gamma_a^2=I_d,\qquad \Gamma_a\Gamma_b+\Gamma_b\Gamma_a=0\qquad(1\leq a\neq b\leq p).
\]
Since $\operatorname{span}_{\R}\{I_d,\Gamma_1,\Gamma_2,\ldots,\Gamma_p\}=\operatorname{span}_{\R}\{I_d,H_1,H_2,\ldots,H_n\}$ and each $\Gamma_a$ is Hermitian, every invariant subspace is reducing, so the irreducibility of $\boldsymbol H$ implies that $\C^d$ is an irreducible module for the complex Clifford algebra generated by these $p$ involutions.
By the standard dimension formula for complex Clifford modules~\cite{AtiyahBottShapiro1964}, we have $d=2^{\lfloor p/2\rfloor}\leq2^{n/2}$, and hence
\[
d^2\leq2^n.
\]

We now verify parts~(ii), (iii) and~(i) in turn, as part~(i) uses part~(ii) for $d\in\{3,5\}$.
For part~(ii), let $n\geq2$ be arbitrary.
When $d=3$, the absence of simple spectrum implies that some $k_\alpha\geq2$ and hence $s\leq d-1=2$; when $d=5$, the absence of a simple eigenvalue implies $k_\alpha\geq2$ for all $\alpha$ and hence $s\leq\lfloor5/2\rfloor=2$.
In both odd dimensions, the $s\leq2$ analysis excludes split factors by reducibility and irreducible quadratics because $d$ is odd.
For part~(iii), where $n=3$ and $d=4$, the absence of a simple eigenvalue gives $s\leq\lfloor4/2\rfloor=2$; split factors are excluded by reducibility and irreducible quadratics are ruled out by $d^2=16>2^3=8$.

For part~(i), where $n=2$, part~(ii) already establishes simple spectrum for $d=3$ and a simple eigenvalue for $d=5$.
When $d=4$, the absence of simple spectrum implies that some $k_\alpha\geq2$ and hence $s\leq d-1=3$; when $d\in\{6,7\}$, the absence of a simple eigenvalue implies $k_\alpha\geq2$ for all $\alpha$ and hence $s\leq\lfloor d/2\rfloor\leq3$.
In all three dimensions $d\in\{4,6,7\}$, the case $s\leq2$ is excluded by the above analysis, since split factors imply reducibility and irreducible quadratics violate $d^2\leq2^2=4$, while for $s=3$ Shapiro's cubic theorem~\cite{Shapiro1982Cubic} decomposes $(H_1,H_2)$ into blocks of size at most three, contradicting irreducibility since $d\geq4$.
\end{proof}

Together with Lemma~\ref{lem:block-peeling}, Lemma~\ref{lem:spectral-choice} settles every irreducible set with $d\geq3$ in the finite-order cases whenever all trace words up to length $3d-3$ are real.

In the inductive proof of Theorem~\ref{thm:unconditional-exact}, discarding trivial low-dimensional blocks leaves only four irreducible two-block configurations $\boldsymbol H=\boldsymbol H^{(1)}\oplus\boldsymbol H^{(2)}$ with $m_1\geq m_2\geq2$: the unequal-size types $3+2$ and $4+3$, and the equal-size types $2+2$ and $3+3$.
When the two blocks have unequal sizes or distinct characteristic polynomials, the following lemma separates $\boldsymbol H^{(1)}$ via a generic simple eigenvalue absent from $\boldsymbol H^{(2)}$.

\begin{lemma}\label{lem:two-block-peeling}
Let $\boldsymbol H=\boldsymbol H^{(1)}\oplus\boldsymbol H^{(2)}$ be a set of Hermitian matrices on $\C^{m_1+m_2}$ with two irreducible blocks of dimensions $m_1\geq m_2\geq2$, and set
\[
T_h(\boldsymbol x)=\sum_{j=1}^n x_j H_j^{(h)},\qquad h=1,2.
\]
Suppose that $T_1(\boldsymbol x)$ has simple spectrum for some $\boldsymbol x\in\R^n$, and assume that either\nopagebreak[4]
\begin{enumerate}[label=(\roman*),leftmargin=*,beginpenalty=10000]
\item $m_1>m_2$, or
\item $m_1=m_2$ and $\det\bigl(\lambda I_{m_1}-T_1(\boldsymbol x)\bigr)\not\equiv\det\bigl(\lambda I_{m_2}-T_2(\boldsymbol x)\bigr)$ as polynomials in $(\boldsymbol x,\lambda)$.
\end{enumerate}
If $\Delta_w(\boldsymbol H)\in\R$ for all $w\in\mathcal W_L^{(n)}$ with $L\geq 3m_1+m_2-3$, then $\boldsymbol H^{(1)}$ admits a common-real basis and $\Delta_w(\boldsymbol H^{(2)})\in\R$ for all $w\in\mathcal W_L^{(n)}$.
\end{lemma}

\begin{proof}
Since $T_1(\boldsymbol x)$ has simple spectrum for some $\boldsymbol x\in\R^n$, the discriminant $\delta_1(\boldsymbol x)=\disc_\lambda\bigl(\det(\lambda I_{m_1}-T_1(\boldsymbol x))\bigr)$ with respect to $\lambda$ is a nonzero polynomial in $\boldsymbol x$.
We first choose $\boldsymbol x_0\in\R^n$ so that the distinct eigenvalue sets $\Lambda_1$ of $T_1(\boldsymbol x_0)$ and $\Lambda_2$ of $T_2(\boldsymbol x_0)$ satisfy $|\Lambda_1|=m_1$ and $\Lambda_1\setminus\Lambda_2\neq\varnothing$.

In case~(i), where $m_1>m_2$, choose $\boldsymbol x_0\in\R^n$ with $\delta_1(\boldsymbol x_0)\neq0$.
Then $|\Lambda_1|=m_1>m_2\geq|\Lambda_2|$, so $\Lambda_1\setminus\Lambda_2\neq\varnothing$.

In case~(ii), where $m_1=m_2$, view
\[
\det\bigl(\lambda I_{m_1}-T_1(\boldsymbol x)\bigr)-\det\bigl(\lambda I_{m_2}-T_2(\boldsymbol x)\bigr)
\]
as a polynomial in $\lambda$ whose coefficients are polynomials in $\boldsymbol x$.
Since this difference does not vanish identically, the coefficient $c(\boldsymbol x)$ of some power of $\lambda$ is a nonzero polynomial in $\boldsymbol x$.
Choose $\boldsymbol x_0\in\R^n$ with $\delta_1(\boldsymbol x_0)c(\boldsymbol x_0)\neq0$.
Then $|\Lambda_1|=m_1$ and the monic characteristic polynomials of $T_1(\boldsymbol x_0)$ and $T_2(\boldsymbol x_0)$ are distinct.
If $\Lambda_1\subseteq\Lambda_2$, then $m_1=|\Lambda_1|\leq|\Lambda_2|\leq m_2=m_1$, which forces $|\Lambda_1|=|\Lambda_2|=m_1$ and hence $\Lambda_1=\Lambda_2$.
Thus $T_1(\boldsymbol x_0)$ and $T_2(\boldsymbol x_0)$ share the same $m_1$ simple eigenvalues, so their monic characteristic polynomials coincide, a contradiction.
Hence, $\Lambda_1\setminus\Lambda_2\neq\varnothing$.

Now choose $\lambda\in\Lambda_1\setminus\Lambda_2$.
Then $\lambda$ is a simple eigenvalue of $T(\boldsymbol x_0)=T_1(\boldsymbol x_0)\oplus T_2(\boldsymbol x_0)$ on $\C^{m_1+m_2}$ with eigenspace in the first block, and its distinct eigenvalue set $\Lambda=\Lambda_1\cup\Lambda_2$ satisfies $|\Lambda|\leq m_1+m_2$.
Since
\[
|\Lambda|-1+2m_1-2\leq 3m_1+m_2-3\leq L,
\]
Lemma~\ref{lem:block-peeling} yields a common-real basis for $\boldsymbol H^{(1)}$ and guarantees that all trace words up to length $L$ on $\boldsymbol H^{(2)}$ are real.
\end{proof}

Note that case~(i) of Lemma~\ref{lem:two-block-peeling} immediately handles both unequal-size configurations.
Here we keep $n\geq2$ arbitrary for type $3+2$, which will also be needed for Corollary~\ref{cor:structural-consequences}(ii).
For type $3+2$ with any $n\geq2$, Lemma~\ref{lem:spectral-choice}(ii) guarantees simple spectrum on $\boldsymbol H^{(1)}$.
Applying Lemma~\ref{lem:two-block-peeling}(i) with $L=3(3)+2-3=8$ then provides a common-real basis for $\boldsymbol H^{(1)}$ and leaves $\boldsymbol H^{(2)}$ with real trace words up to length $8$, so $\boldsymbol H^{(2)}$ admits a common-real basis by Lemma~\ref{lem:two-dim}(iii), which requires real trace words up to length $3\leq8$.
Similarly, for type $4+3$ with $n=2$, Lemma~\ref{lem:spectral-choice}(i) guarantees simple spectrum on $\boldsymbol H^{(1)}$.
Applying Lemma~\ref{lem:two-block-peeling}(i) with $L=3(4)+3-3=12$ then provides a common-real basis for $\boldsymbol H^{(1)}$ and leaves $\boldsymbol H^{(2)}$ with real trace words up to length $12$, so $\boldsymbol H^{(2)}$ admits a common-real basis by Lemmas~\ref{lem:spectral-choice}(i) and~\ref{lem:block-peeling}, which require real trace words up to length $6\leq12$.

It remains to deal with the equal-size configurations $2+2$ and $3+3$.
When $m_1=m_2$ and the two blocks are isospectral, Lemma~\ref{lem:two-block-peeling} does not apply because every eigenvalue of $T_1(\boldsymbol x)$ also belongs to $T_2(\boldsymbol x)$.
In that case, the two blocks may fail to admit common-real bases individually while forming a complex-conjugate pair whose imaginary parts cancel in every trace word.
We first show that any complex-conjugate direct sum admits a common-real basis.

\begin{lemma}\label{lem:conj-real}
Let $N_1,N_2,\ldots,N_n$ be $m\times m$ Hermitian matrices. Then the set
\[
N_1\oplus\overline{N_1},\ N_2\oplus\overline{N_2},\ \ldots,\ N_n\oplus\overline{N_n}
\]
on $\C^{2m}$ admits a common-real basis.
\end{lemma}

\begin{proof}
Consider the matrix
\[
U_m=\frac{1}{\sqrt2}\begin{pmatrix}I_m&\mathrm i I_m\\I_m&-\mathrm i I_m\end{pmatrix}.
\]
For an $m\times m$ matrix $N$, write $\operatorname{Re}N=(N+\overline N)/2$ and $\operatorname{Im}N=(N-\overline N)/(2\mathrm i)$ for its entrywise real and imaginary parts.
Direct multiplication shows that $U_m$ is unitary and
\[
U_m^\dagger(N\oplus\overline N)U_m=
\begin{pmatrix}\operatorname{Re}N&-\operatorname{Im}N\\
\operatorname{Im}N&\operatorname{Re}N\end{pmatrix}.
\]
When $N$ is Hermitian, $(\operatorname{Re}N)^{\mathsf T}=\operatorname{Re}N$ and $(\operatorname{Im}N)^{\mathsf T}=-\operatorname{Im}N$, so the right-hand side is real symmetric.
Thus, the same unitary $U_m$ simultaneously transforms $N_1\oplus\overline{N_1},\,N_2\oplus\overline{N_2},\,\ldots,\,N_n\oplus\overline{N_n}$ into real symmetric matrices, which proves the claim.
\end{proof}

From Lemmas~\ref{lem:two-dim}, \ref{lem:spectral-choice}, \ref{lem:two-block-peeling} and~\ref{lem:conj-real}, we obtain the following result for the equal-size configurations $2+2$ and $3+3$.

\begin{lemma}\label{lem:isospectral-cancellation}
Let $\boldsymbol H=\boldsymbol H^{(1)}\oplus\boldsymbol H^{(2)}$ be a set of Hermitian matrices decomposing orthogonally into two equal-size irreducible blocks.
\begin{enumerate}[label=(\roman*),leftmargin=*]
\item {\bfseries\boldmath Type $2+2$ with $d=4$ and any $n\geq2$.} If $\Delta_w(\boldsymbol H)\in\R$ for all $w\in\mathcal W_5^{(n)}$, then $\boldsymbol H$ admits a common-real basis.
\item {\bfseries\boldmath Type $3+3$ with $d=6$ and $n=2$.} If $\boldsymbol H=(A_1,B_1)\oplus(A_2,B_2)$ satisfies $\Delta_w(\boldsymbol H)\in\R$ for all $w\in\mathcal W_{10}^{(2)}$, then $\boldsymbol H$ admits a common-real basis.
\end{enumerate}
\end{lemma}

\begin{proof}
\proofstepinline{Part~(i).}
For type $2+2$ and $h=1,2$, write $H_j^{(h)}=c_j^{(h)}I_2+\boldsymbol v_j^{(h)}\cdot\boldsymbol\sigma$ and
\[
T_h(\boldsymbol x)=\sum_{j=1}^n x_j H_j^{(h)}=\ell_h(\boldsymbol x)I_2+\boldsymbol v^{(h)}(\boldsymbol x)\cdot\boldsymbol\sigma,
\]
with characteristic polynomial $p_h(\boldsymbol x,\lambda)=\bigl(\lambda-\ell_h(\boldsymbol x)\bigr)^2-Q_h(\boldsymbol x)$, where $Q_h(\boldsymbol x)=\|\boldsymbol v^{(h)}(\boldsymbol x)\|^2$.
Since $\boldsymbol H^{(h)}$ is irreducible, the vectors $\{\boldsymbol v_j^{(h)}\}_{j=1}^n$ are noncollinear, so $Q_h\not\equiv0$ and $T_1(\boldsymbol x)$ has simple spectrum whenever $Q_1(\boldsymbol x)>0$.

If $p_1(\boldsymbol x,\lambda)\not\equiv p_2(\boldsymbol x,\lambda)$, then Lemma~\ref{lem:two-block-peeling}(ii) with $3(2)+2-3=5$ provides a common-real basis for $\boldsymbol H^{(1)}$ and leaves $\boldsymbol H^{(2)}$ with real trace words up to length $5$, and hence up to length $3$, so $\boldsymbol H^{(2)}$ admits a common-real basis by Lemma~\ref{lem:two-dim}(iii).

Suppose instead that $p_1(\boldsymbol x,\lambda)\equiv p_2(\boldsymbol x,\lambda)$.
By equating coefficients, we get $c_j^{(1)}=c_j^{(2)}$ for all $j$ and
\[
\left\|\sum_{j=1}^n x_j\boldsymbol v_j^{(1)}\right\|^2
=\left\|\sum_{j=1}^n x_j\boldsymbol v_j^{(2)}\right\|^2
\qquad(\forall\, \boldsymbol x\in\R^n).
\]
By polarization, $\boldsymbol v_i^{(1)}\cdot\boldsymbol v_j^{(1)}=\boldsymbol v_i^{(2)}\cdot\boldsymbol v_j^{(2)}$ for all $i,j$, so $\operatorname{span}_{\R}\{\boldsymbol v_j^{(1)}\}_{j=1}^n$ and $\operatorname{span}_{\R}\{\boldsymbol v_j^{(2)}\}_{j=1}^n$ have the same dimension $r\in\{2,3\}$.
If $r=2$, each block has Pauli vectors lying in a common plane through the origin and admits a common-real basis separately by Lemma~\ref{lem:two-dim}(ii).

If $r=3$, choose $i_1,i_2,i_3$ such that $\boldsymbol v_{i_1}^{(1)},\boldsymbol v_{i_2}^{(1)},\boldsymbol v_{i_3}^{(1)}$ form a basis of $\R^3$, and define the linear map $O$ on this basis by $O\boldsymbol v_{i_a}^{(1)}=\boldsymbol v_{i_a}^{(2)}$ for $a=1,2,3$.
Since all pairwise inner products match, $O$ belongs to $O(3)$.
Moreover, for every $j$ and each $a\in\{1,2,3\}$,
\[
\bigl(O\boldsymbol v_j^{(1)}\bigr)\cdot\boldsymbol v_{i_a}^{(2)}
=\bigl(O\boldsymbol v_j^{(1)}\bigr)\cdot\bigl(O\boldsymbol v_{i_a}^{(1)}\bigr)
=\boldsymbol v_j^{(1)}\cdot\boldsymbol v_{i_a}^{(1)}
=\boldsymbol v_j^{(2)}\cdot\boldsymbol v_{i_a}^{(2)},
\]
and since $\{\boldsymbol v_{i_a}^{(2)}\}_{a=1}^3$ is a basis of $\R^3$, this implies $O\boldsymbol v_j^{(1)}=\boldsymbol v_j^{(2)}$ for every $j$.
From Eq.~\eqref{eq:pauli-triple-trace}, we obtain
\[
\operatorname{Im}\Tr(H_{i_1}H_{i_2}H_{i_3})
=2(1+\det O)\det\bigl(\boldsymbol v_{i_1}^{(1)},\boldsymbol v_{i_2}^{(1)},\boldsymbol v_{i_3}^{(1)}\bigr).
\]
Since all trace words of length $3\leq5$ are real, this implies $\det O=-1$.
Set $J_y=\operatorname{diag}(1,-1,1)$, so that $\overline{H_j^{(1)}}=c_j^{(1)}I_2+(J_y\boldsymbol v_j^{(1)})\cdot\boldsymbol\sigma$ and $R=OJ_y\in SO(3)$ satisfies $RJ_y=O$.
Let $U\in SU(2)$ be a unitary corresponding to $R$. Then we have
\[
U\overline{H_j^{(1)}}U^\dagger=H_j^{(2)},\qquad j=1,2,\ldots,n.
\]
Hence, $\boldsymbol H$ is unitarily equivalent to $\boldsymbol H^{(1)}\oplus\overline{\boldsymbol H^{(1)}}$, which admits a common-real basis by Lemma~\ref{lem:conj-real}.

\proofstep{Part~(ii).}
By Lemma~\ref{lem:spectral-choice}(i), some real linear combination has simple spectrum on the first block.
If $\det(\lambda I_3-xA_1-yB_1)\not\equiv\det(\lambda I_3-xA_2-yB_2)$, then Lemma~\ref{lem:two-block-peeling}(ii) with $3(3)+3-3=9\leq10$ gives a common-real basis for the first block and leaves the second block with real trace words up to length $10$, so the second block admits a common-real basis by Lemmas~\ref{lem:spectral-choice}(i) and~\ref{lem:block-peeling}, which require real trace words up to length $6\leq10$.

Assume now that $\det(\lambda I_3-xA_1-yB_1)\equiv\det(\lambda I_3-xA_2-yB_2)$ as polynomials in $(x,y,\lambda)$, and write $A=A_1\oplus A_2$ and $B=B_1\oplus B_2$.
Note that an invertible real linear transformation $(A,B)\mapsto(\tilde A,\tilde B)$ preserves the block decomposition, isospectrality, the existence of a common-real basis and the reality of trace words up to any fixed length.
We take a real linear combination with simple spectrum on both blocks as the new $A$ and apply a block-diagonal unitary transformation to order the eigenbases identically, so that
\[
A_1=A_2=\operatorname{diag}(a_1,a_2,a_3),\qquad
(a_1-a_2)(a_1-a_3)(a_2-a_3)\neq0,
\]
and we write $B_h=(b_{ij}^{(h)})$, $z_h=b_{12}^{(h)}b_{23}^{(h)}b_{31}^{(h)}$ and $C_h=[A_h,B_h]$ for $h=1,2$.

For $k\in\{3,5\}$, each $C_h^k$ is anti-Hermitian and thus has purely imaginary trace, so $\Tr(C_1^k)+\Tr(C_2^k)\in\mathrm i\R$.
On the other hand, $\Tr(C_1^k)+\Tr(C_2^k)=\Tr\bigl([A,B]^k\bigr)$ expands into a real linear combination of binary trace words of $\boldsymbol H$ of length $2k\leq10$, which is real by assumption; hence $\Tr(C_1^k)+\Tr(C_2^k)=0$.
Moreover, $C_h$ is a traceless $3\times3$ matrix with entries $(C_h)_{ij}=(a_i-a_j)b_{ij}^{(h)}$, so its eigenvalues sum to zero and
\[
\Tr(C_h^3)=3\det C_h=-6\mathrm i(a_1-a_2)(a_1-a_3)(a_2-a_3)\operatorname{Im}z_h,
\]
which yields $\operatorname{Im}z_1=-\operatorname{Im}z_2$.

If $\operatorname{Im}z_1=0$, then $z_1,z_2\in\R$.
In each block, we rephase the eigenvectors of $A_h$ via $|\tilde i\rangle=\mathrm e^{\mathrm i\theta_i}|i\rangle$, which leaves $A_h$ unchanged.
When $z_h\neq0$, we choose $\theta_i$ to render the nonzero entries $b_{12}^{(h)}$ and $b_{23}^{(h)}$ real; since $z_h=b_{12}^{(h)}b_{23}^{(h)}b_{31}^{(h)}\in\R$ is unchanged by rephasing, this also makes $b_{31}^{(h)}\in\R$.
When $z_h=0$, at most two off-diagonal entries above the diagonal are nonzero, so we can choose $\theta_i$ to render all of them real.
Thus, each block admits a common-real basis separately.

Assume now that $\operatorname{Im}z_1\neq0$, so that $\Tr(C_1^3)=-\Tr(C_2^3)\neq0$.
By the Cayley-Hamilton theorem for the traceless $3\times3$ matrix $C_h$,
\[
C_h^3=\frac{1}{2}\Tr(C_h^2)C_h+\frac{1}{3}\Tr(C_h^3)I_3.
\]
If we multiply both sides by $C_h^2$ and take the trace, we obtain
\[
\Tr(C_h^5)=\frac{5}{6}\Tr(C_h^2)\Tr(C_h^3).
\]
Together with $\Tr(C_1^5)+\Tr(C_2^5)=0$ and $\Tr(C_1^3)=-\Tr(C_2^3)\neq0$, this gives $\Tr(C_1^2)=\Tr(C_2^2)$.

For $t\in\R$, we expand the determinant $\det(\lambda I_3-A_h-tB_h)$ as
\begin{equation}
\label{eq:three-three-det-expansion}
\det(\lambda I_3-A_h-tB_h)=\prod_{i=1}^3(\lambda-a_i-tb_{ii}^{(h)})-t^2\sum_{k=1}^3(\lambda-a_k-tb_{kk}^{(h)})|b_{ij}^{(h)}|^2 - 2t^3\operatorname{Re}z_h,
\end{equation}
where for each $k\in\{1,2,3\}$, $\{i,j\}=\{1,2,3\}\setminus\{k\}$ denotes the remaining two indices.
From Eq.~\eqref{eq:three-three-det-expansion} and $\det(\lambda I_3-A_1-tB_1)\equiv\det(\lambda I_3-A_2-tB_2)$, comparing the coefficients of $t$ yields
\[
\sum_{r=1}^3 b_{rr}^{(1)}\prod_{l\neq r}(\lambda-a_l)
=\sum_{r=1}^3 b_{rr}^{(2)}\prod_{l\neq r}(\lambda-a_l).
\]
Evaluating at $\lambda=a_i$ and using the distinctness of $a_1,a_2,a_3$ gives $b_{ii}^{(1)}=b_{ii}^{(2)}$ for $i=1,2,3$.
The diagonal product thus cancels from the difference of the two determinants, leaving
\[
t^2\sum_{k=1}^3(\lambda-a_k-tb_{kk}^{(1)})\eta_{ij}+2t^3(\operatorname{Re}z_1-\operatorname{Re}z_2)\equiv0,\qquad
\eta_{ij}=|b_{ij}^{(1)}|^2-|b_{ij}^{(2)}|^2.
\]
Setting the coefficients of $t^2\lambda$ and $t^2$ to zero, we obtain
\[
\sum_{k=1}^3\eta_{ij}=0,\qquad \sum_{k=1}^3 a_k\eta_{ij}=0.
\]

Let $s=a_1+a_2+a_3$ and $e_2=a_1a_2+a_1a_3+a_2a_3$.
Since $a_i+a_j=s-a_k$ and $a_ia_j=e_2-sa_k+a_k^2$, we obtain
\[
(a_i-a_j)^2=(a_i+a_j)^2-4a_ia_j=(s^2-4e_2)+2sa_k-3a_k^2.
\]
Substituting this relation into $\Tr(C_1^2)-\Tr(C_2^2)=-2\sum_{k=1}^3(a_i-a_j)^2\eta_{ij}=0$ and using the first two sums, we obtain $\sum_{k=1}^3 a_k^2\eta_{ij}=0$.
This yields the $3\times3$ Vandermonde system
\[
\sum_{k=1}^3 a_k^r\eta_{ij}=0,\qquad r=0,1,2.
\]
Since $a_1,a_2,a_3$ are distinct, it follows that $\eta_{ij}=0$, so $|b_{ij}^{(1)}|=|b_{ij}^{(2)}|$ for all $i<j$.
The entire first sum then vanishes identically, leaving $2t^3(\operatorname{Re}z_1-\operatorname{Re}z_2)\equiv0$, so $\operatorname{Re}z_1=\operatorname{Re}z_2$; together with $\operatorname{Im}z_1=-\operatorname{Im}z_2$, this gives $z_2=\overline{z_1}$.

Finally, since $\operatorname{Im}z_1=-\operatorname{Im}z_2\neq0$, all three off-diagonal entries in each block are nonzero.
In each block, we can rephase the eigenvectors of $A_h$ so that $b_{12}^{(h)},b_{23}^{(h)}>0$, which leaves $z_h$ and the moduli $|b_{ij}^{(h)}|$ unchanged.
In these rephased bases, $b_{12}^{(1)}=b_{12}^{(2)}>0$ and $b_{23}^{(1)}=b_{23}^{(2)}>0$, so $z_2=\overline{z_1}$ implies $b_{31}^{(2)}=\overline{b_{31}^{(1)}}$; combined with $b_{ii}^{(1)}=b_{ii}^{(2)}\in\R$ and Hermiticity, this yields $(A_2,B_2)=(\overline{A_1},\overline{B_1})$.
Hence, $\boldsymbol H$ is unitarily equivalent to $(A_1,B_1)\oplus(\overline{A_1},\overline{B_1})$ and admits a common-real basis by Lemma~\ref{lem:conj-real}.
\end{proof}

We now prove Theorem~\ref{thm:unconditional-exact} by induction on $d$.
Table~\ref{tab:thm2-cases} summarizes the block partitions left after discarding low-dimensional blocks.

\begin{table}[!htbp]
\caption{Block partitions with no discarded blocks, satisfying $m_\alpha\geq2$ for $n\geq3$ and $m_\alpha\geq3$ for $n=2$, in the inductive proof of Theorem~\ref{thm:unconditional-exact}.}
\label{tab:thm2-cases}
\centering
\begin{minipage}{0.85\linewidth}
\begin{ruledtabular}
\begin{tabular}{cccc}
Partition & $(d,n)$ & Resolving lemmas & Required word length \\
\colrule
$d$ & All finite-order $(d,n)$ with $d\geq3$ & Lemmas~\ref{lem:spectral-choice} and~\ref{lem:block-peeling} & $3d-3$ \\
$2+2$ & $(4,3)$ & Lemma~\ref{lem:isospectral-cancellation}(i) & $5\leq 9=3d-3$ \\
$3+2$ & $(5,3)$ & Lemmas~\ref{lem:two-dim}(iii), \ref{lem:spectral-choice}(ii) and~\ref{lem:two-block-peeling}(i) & $8\leq 12=3d-3$ \\
$3+3$ & $(6,2)$ & Lemma~\ref{lem:isospectral-cancellation}(ii) & $10\leq 15=3d-3$ \\
$4+3$ & $(7,2)$ & Lemmas~\ref{lem:block-peeling}, \ref{lem:spectral-choice}(i) and~\ref{lem:two-block-peeling}(i) & $12\leq 18=3d-3$ \\
\end{tabular}
\end{ruledtabular}
\end{minipage}
\end{table}

\begin{proof}[Proof of Theorem~\ref{thm:unconditional-exact}]
For $d=2$, Lemma~\ref{lem:two-dim} gives $\ellim(2,2)=0$.
For $n\geq3$, combining Theorem~\ref{thm:simp-exact-all} (lower bound) with Lemma~\ref{lem:two-dim} (upper bound) yields
\[
3=\ellim^{\mathrm{simp}}(2,n)\leq\ellim(2,n)\leq3,
\]
so $\ellim(2,n)=3$.
For every listed pair $(d,n)$ with $d\geq3$, the necessity of real trace words follows from unitary invariance, and the matching lower bound $\ellim(d,n)\geq3d-3$ is already given by Theorem~\ref{thm:simp-exact-all}.

To prove sufficiency, set
\[
L(d,n)=
\begin{cases}
0,& d=2,\ n=2,\\
3,& d=2,\ n\geq3,\\
3d-3,& d\geq3,
\end{cases}
\]
for every listed pair $(d,n)$.
We use induction on $d\geq2$ to show that any set of $d\times d$ Hermitian matrices $\boldsymbol H=(H_1,H_2,\ldots,H_n)$ satisfying
\[
\Delta_w(\boldsymbol H)\in\R\qquad\forall\, w\in\mathcal W_{L(d,n)}^{(n)}
\]
admits a common-real basis.
The base case $d=2$ holds by Lemma~\ref{lem:two-dim}(iii).

Let $d\geq3$, and decompose $\C^d$ into irreducible blocks as
\[
\C^d=\bigoplus_{\alpha=1}^k\mathcal B_\alpha,
\qquad
m_1\geq m_2\geq\cdots\geq m_k\geq1,
\]
where $m_\alpha=\dim\mathcal B_\alpha$.
We discard every one-dimensional block and, when $n=2$, every two-dimensional block as well.
Since every one-dimensional Hermitian block is trivially real and every two-dimensional pair admits a common-real basis by Lemma~\ref{lem:two-dim}(iii), all the discarded blocks admit common-real bases and contribute purely real trace words.
Let $\mathcal B'\subseteq\C^d$ be the orthogonal complement of the direct sum of the discarded blocks, and set $d'=\dim\mathcal B'$.
Then $d'\in\{0,2,3,\ldots,d\}$, and the restriction $\boldsymbol H|_{\mathcal B'}$ still has real trace words up to length $3d-3$.

Three cases arise for $d'$.

\proofstep{Case 1.}
For $d'=0$, every block has been discarded, so $\boldsymbol H$ already admits a common-real basis.

\proofstep{Case 2.}
For $2\leq d'\leq d-1$, $(d',n)$ is also a finite-order case, and its threshold satisfies
\[
L(d',n)\leq
\begin{cases}
3\leq 6=3d-3,& d=3,\\
\max(3,3d'-3)\leq 3d-6<3d-3,& d\geq4.
\end{cases}
\]
By the induction hypothesis, $\boldsymbol H|_{\mathcal B'}$ admits a common-real basis.

\proofstep{Case 3.}
For $d'=d$, no block is discarded, so in the finite-order range we have
\[
m_\alpha\geq2\quad(d=3,\ n\geq4;\ \text{or}\ 3\leq d\leq5,\ n=3),
\qquad
m_\alpha\geq3\quad(3\leq d\leq7,\ n=2).
\]
The only possible partitions are the single block $d$, which is the sole possibility for $d=3$ with $n\geq4$, and the four two-block partitions listed in Table~\ref{tab:thm2-cases}.
For the single block $d$, Lemma~\ref{lem:spectral-choice} guarantees that some real linear combination has a simple eigenvalue on $\C^d$ for every finite-order pair $(d,n)$ with $d\geq3$.
Since all trace words of length at most $3d-3$ are real, Lemma~\ref{lem:block-peeling} yields a common-real basis on $\C^d$.
For the four two-block partitions in Table~\ref{tab:thm2-cases}, the unequal-size cases follow as shown after Lemma~\ref{lem:two-block-peeling} and the equal-size cases follow from Lemma~\ref{lem:isospectral-cancellation}; the required word lengths are all at most $3d-3$:
\begin{alignat*}{2}
2+2\ \text{at}\ (d,n)=(4,3):&\quad 5\leq 9=3d-3 &&\quad \text{[Lemma~\ref{lem:isospectral-cancellation}(i)]},\\*
3+2\ \text{at}\ (d,n)=(5,3):&\quad 8\leq 12=3d-3 &&\quad \text{[Lemmas~\ref{lem:two-dim}(iii), \ref{lem:spectral-choice}(ii) and~\ref{lem:two-block-peeling}(i)]},\\*
3+3\ \text{at}\ (d,n)=(6,2):&\quad 10\leq 15=3d-3 &&\quad \text{[Lemma~\ref{lem:isospectral-cancellation}(ii)]},\\*
4+3\ \text{at}\ (d,n)=(7,2):&\quad 12\leq 18=3d-3 &&\quad \text{[Lemmas~\ref{lem:block-peeling}, \ref{lem:spectral-choice}(i) and~\ref{lem:two-block-peeling}(i)]}.
\end{alignat*}

In all three cases, taking the union of the common-real bases on the discarded blocks and on $\mathcal B'$ gives a common-real basis on $\C^d$.
Restricting to density operators yields $\ellim(d,n)\leq L(d,n)$, which together with the matching lower bound proves Eq.~\eqref{eq:unconditional-exact-values} and the stated criterion.
\end{proof}

Two structural consequences follow from Lemmas~\ref{lem:block-peeling}, \ref{lem:two-dim}, \ref{lem:spectral-choice}, \ref{lem:two-block-peeling} and~\ref{lem:isospectral-cancellation}, together with the block reduction in the proof of Theorem~\ref{thm:unconditional-exact}.

\begin{corollary}\label{cor:structural-consequences}
\begin{enumerate}[label=(\roman*),leftmargin=*]
\item Every reducible set of Hermitian matrices in the finite-order cases admits a common-real basis if and only if all its trace words of length at most $3d-6$ are real.
In particular, for every finite-order pair $(d,n)$ with $3\leq d\leq7$, any set whose first nonreal trace word appears beyond length $3d-6$ is irreducible.
\item For $d=5$ and any $n\geq2$, every set of Hermitian matrices on $\C^5$ whose orthogonal block decomposition is other than $4+1$ admits a common-real basis if and only if all its trace words of length at most $12$ are real.
Consequently, any set of $n\geq4$ five-dimensional states whose trace words are real up to length $12$, and in particular at every length, without admitting a common-real basis must decompose orthogonally into an irreducible four-dimensional block and a one-dimensional block.
\end{enumerate}
\end{corollary}

\begin{proof}
\proofstepinline{Part~(i).}
Necessity always holds by unitary invariance, so we prove sufficiency.
Consider any reducible set with $k\geq2$ irreducible blocks among the finite-order cases.
For $d=2$, the only reducible partition is $1+1$, for which a common-real basis always exists (threshold length $3d-6=0$); for $d=3$, discarding low-dimensional blocks leaves $d'=0$ or $2$, for which real trace words up to length at most $3d-6=3$ suffice.
For $4\leq d\leq7$, whenever at least one block is discarded, the remaining dimension satisfies either $d'=0$ (threshold length $0$) or $2\leq d'\leq d-1$ (threshold length $L(d',n)\leq3d-6$, with equality attained at $(d-1)+1$).
The remaining partitions $2+2$, $3+2$, $3+3$ and $4+3$ require real trace words only up to lengths $5,8,10,12$ in Table~\ref{tab:thm2-cases}, all strictly below $3d-6$.
Hence, every reducible set in the finite-order cases admits a common-real basis whenever all its trace words of length at most $3d-6$ are real, so for $3\leq d\leq7$ any set whose first nonreal trace word appears beyond length $3d-6$ must be irreducible.

\proofstep{Part~(ii).}
For $d=5$ and any $n\geq2$, discarding one-dimensional blocks reduces every partition of $5$ other than $4+1$ to $5$, $3+2$, $3$, $2+2$, $2$ or $0$.
Since Lemmas~\ref{lem:block-peeling}, \ref{lem:two-dim}(iii), \ref{lem:spectral-choice}(ii), \ref{lem:two-block-peeling}(i) and~\ref{lem:isospectral-cancellation}(i) all hold for every $n\geq2$, for these six reduced configurations real trace words up to lengths $12$, $8$, $6$, $5$, $3$ and $0$, respectively, suffice to guarantee a common-real basis.
Necessity again holds by unitary invariance.
Thus, for all $n\geq2$, every set of Hermitian matrices on $\C^5$ with an orthogonal decomposition other than $4+1$ admits a common-real basis if and only if all its trace words of length at most $12$ are real, which yields the claimed block structure for any set with real trace words up to length $12$ that admits no common-real basis.
\end{proof}

\section{Proofs of Theorems~\ref{thm:pairwise-order} and~\ref{thm:pairwise-obstruction}}
\label{app:pairwise}

\subsection{Proof of Theorem~\ref{thm:pairwise-order}}
\label{app:thm3}

\begin{proof}
\proofstepinline{Part~(i).}
Since the set $\boldsymbol\rho$ is pairwise realifiable, we have $\operatorname{Im}\Delta_w(\boldsymbol\rho)=0$ for every binary word.
Thus, testing words in $\mathcal W_{3d-3}^{(n)}$ with at least three distinct labels is equivalent to testing all the words in $\mathcal W_{3d-3}^{(n)}$, and the claimed criterion follows directly from Theorem~\ref{thm:simp-exact-all}.

\proofstep{Part~(ii).}
We first construct a pairwise-realifiable Hermitian triple $(A,P,Q)$, where $A$ is diagonal with simple spectrum and $P=|\psi\rangle\langle\psi|$, $Q=|\phi\rangle\langle\phi|$ are rank-one projections.
We choose them so that the transition moments $\langle\psi|A^p|\phi\rangle$ vanish for $0\leq p\leq d-3$ and take nonzero real and purely imaginary values at $p=d-2$ and $p=d-1$, respectively.
Set $A=\operatorname{diag}(1,2,\ldots,d)$, and consider the linear system for $\boldsymbol u=(u_1,u_2,\ldots,u_d)^{\mathsf T}\in\C^d$,
\[
\sum_{j=1}^d j^p u_j=
\begin{cases}
0,& 0\leq p\leq d-3,\\
1,& p=d-2,\\
\mathrm i,& p=d-1.
\end{cases}
\]
Its coefficient matrix with entries $j^p$ ($0\leq p\leq d-1$, $1\leq j\leq d$) is an invertible $d\times d$ Vandermonde matrix, so there exists a unique nonzero solution $\boldsymbol u$ with $N=\sum_{j=1}^d|u_j|>0$.

Define two unit vectors $|\psi\rangle,|\phi\rangle\in\C^d$ in the standard basis by
\[
\psi_j=\sqrt{\frac{|u_j|}{N}},\qquad
\phi_j=
\begin{cases}
\dfrac{u_j}{\sqrt{N|u_j|}},& u_j\neq0,\\[8pt]
0,& u_j=0,
\end{cases}
\qquad j=1,2,\ldots,d.
\]
Then $\overline{\psi_j}\phi_j=u_j/N$ for every $j$, which gives
\begin{equation}
\label{eq:pairwise-matrix-elements}
\langle\psi|A^p|\phi\rangle=\frac{1}{N}\sum_{j=1}^d j^p u_j=
\begin{cases}
0,& 0\leq p\leq d-3,\\
1/N,& p=d-2,\\
\mathrm i/N,& p=d-1.
\end{cases}
\end{equation}
Set $P=|\psi\rangle\langle\psi|$ and $Q=|\phi\rangle\langle\phi|$.
Note that any Hermitian matrix $X$ and any rank-one projection $|\chi\rangle\langle\chi|$ admit a common-real basis: one can diagonalize $X$ and rephase its eigenvectors so that all components of $|\chi\rangle$ become real.
Hence, every pair from $\{A,P,Q\}$ admits a common-real basis, and every binary trace word in $\{A,P,Q\}$ is real.

Next, consider any word $w$ of length $|w|\leq2d-2$ that contains all three operators $A,P,Q$.
By cyclicity of the trace, we have
\[
\Tr w(A,P,Q)=\Tr\bigl(A^{p_1}X_1A^{p_2}X_2\cdots A^{p_k}X_k\bigr)=\prod_{j=1}^k\langle\chi_{j-1}|A^{p_j}|\chi_j\rangle,
\]
where $k\geq2$, $X_j=|\chi_j\rangle\langle\chi_j|\in\{P,Q\}$ with $\chi_j\in\{\psi,\phi\}$ and $\chi_0=\chi_k$, $p_j\geq0$, $|w|=k+\sum_{j=1}^k p_j$ and both $\psi$ and $\phi$ appear.

Because the sequence $(\chi_0,\chi_1,\ldots,\chi_k)$ starts and ends at the same label $\chi_0=\chi_k$ and uses only $\psi$ and $\phi$, the transitions $\psi\to\phi$ and $\phi\to\psi$ among adjacent pairs $(\chi_{j-1},\chi_j)$ ($j=1,2,\ldots,k$) occur an equal number of times $t\geq1$.
This yields $2t$ off-diagonal factors with $\chi_{j-1}\neq\chi_j$, while every diagonal factor with $\chi_{j-1}=\chi_j$ is real by the Hermiticity of $A^{p_j}$.
If any off-diagonal factor has $p_j\leq d-3$, then it vanishes by Eq.~\eqref{eq:pairwise-matrix-elements} and the entire trace is zero.
Otherwise, every off-diagonal factor satisfies $p_j\geq d-2$, so
\[
2d-2\geq|w|\geq 2t+2t(d-2)=2t(d-1).
\]
Since $d\geq3$, this implies $t=1$, leaving two off-diagonal factors $\langle\psi|A^a|\phi\rangle$ and $\langle\phi|A^b|\psi\rangle$ with $a,b\geq d-2$.
Because $k\geq2$ and all diagonal exponents are nonnegative, we have
\[
2d-2=2+2(d-2)\leq 2+a+b\leq|w|\leq2d-2,
\]
which forces $a=b=d-2$.
Their product $\langle\psi|A^{d-2}|\phi\rangle\langle\phi|A^{d-2}|\psi\rangle=|\langle\psi|A^{d-2}|\phi\rangle|^2$ is therefore real, so $\Tr w(A,P,Q)\in\R$.
At length $2d-1$, by contrast, we obtain
\[
\Tr(A^{d-2}PA^{d-1}Q)=\langle\phi|A^{d-2}|\psi\rangle\langle\psi|A^{d-1}|\phi\rangle=\frac{\mathrm i}{N^2}.
\]

We now define the positive-definite density operators
\begin{equation}
\label{eq:pairwise-lower-bound-states}
\rho_1=\frac{A}{\Tr A},\qquad
\rho_2=\frac{1}{2d}I_d+\frac{1}{2} P,\qquad
\rho_3=\frac{1}{2d}I_d+\frac{1}{2} Q.
\end{equation}
For $n\geq4$, set $\rho_k=(1-s_k)\rho_1+s_k\rho_2$ for $k=4,5,\ldots,n$ with pairwise distinct $s_4,s_5,\ldots,s_n\in(0,1)$.
In Eq.~\eqref{eq:pairwise-lower-bound-states}, since $\rho_1=A/\Tr A$ has simple spectrum, we have $\boldsymbol\rho=(\rho_1,\rho_2,\ldots,\rho_n)\in\D_{d,n}^{\mathrm{simp}}$.
Because $\rho_2$ and $\rho_3$ are real affine shifts of the rank-one projections $P$ and $Q$, the rephasing argument above shows that every pair containing $\rho_2$ or $\rho_3$ admits a common-real basis.
Every remaining pair lies in $\operatorname{span}_{\R}\{\rho_1,\rho_2\}$ and shares the common-real basis of $(\rho_1,\rho_2)$, so $\boldsymbol\rho$ is pairwise realifiable.

Notice that each $\rho_j$ lies in $\operatorname{span}_{\R}\{I_d,A,P,Q\}$.
By multilinearity, every $\Delta_w(\boldsymbol\rho)$ with $w\in\mathcal W_{2d-2}^{(n)}$ can be written as a real linear combination of the constant term $\Tr(I_d)=d$ and trace words of $(A,P,Q)$ of length at most $2d-2$.
Hence, $\operatorname{Im}\Delta_w(\boldsymbol\rho)=0$ for all $w\in\mathcal W_{2d-2}^{(n)}$.
When we expand $\Tr(\rho_1^{d-2}\rho_2\rho_1^{d-1}\rho_3)$, every term that picks $I_d$ from $\rho_2$ or $\rho_3$ becomes a binary trace word in $(A,P,Q)$, which is real.
This leaves
\[
\operatorname{Im}\Tr(\rho_1^{d-2}\rho_2\rho_1^{d-1}\rho_3)
=\frac{\operatorname{Im}\Tr(A^{d-2}PA^{d-1}Q)}{4(\Tr A)^{2d-3}}
=\frac{1}{4N^2(\Tr A)^{2d-3}}\neq0.
\]

Finally, $\rho_1\neq\rho_2$ because $\rho_1$ has $d\geq3$ distinct eigenvalues whereas $\rho_2$ has only two, so $\rho_1$ and $\rho_2$, together with $\rho_4,\rho_5,\ldots,\rho_n$ for $n\geq4$, are pairwise distinct.
Moreover, $\rho_3\notin\operatorname{span}_{\R}\{\rho_1,\rho_2\}$, since $(\rho_1,\rho_2)$ admits a common-real basis whereas $(\rho_1,\rho_2,\rho_3)$ does not.
Hence, all $n$ states are pairwise distinct.
Together with part~(i), this length-$(2d-1)$ trace word shows that the smallest order $L$ over pairwise-realifiable sets in $\D_{d,n}^{\mathrm{simp}}$ lies in $[2d-1,3d-3]$ for all $d\geq3$ and $n\geq3$.
For $d=2$, every qubit pair admits a common-real basis by Lemma~\ref{lem:two-dim}(iii), so Theorem~\ref{thm:simp-exact-all} gives $L=\ellim^{\mathrm{simp}}(2,n)=3$.
\end{proof}

\subsection{Proof of Theorem~\ref{thm:pairwise-obstruction}}
\label{app:thm4}

To prove Theorem~\ref{thm:pairwise-obstruction}, we first state an antiunitary obstruction criterion in dimensions $d_0\in\{4,6\}$, then construct explicit base sets at $d_0=4$ and $d_0=6$ and finally lift them to all $d>d_0$.

\begin{proof}
Let $M_d(\C)$ denote the algebra of $d\times d$ complex matrices, and write $\{\boldsymbol H\}'=\{X\in M_{d_0}(\C):[X,H_j]=0\text{ for all }j\}$ for the commutant of a Hermitian set $\boldsymbol H$ on $\C^{d_0}$.
Following Ref.~\cite{WangGuo2026}, suppose that $d_0$ is even and that $\boldsymbol H$ has trivial commutant $\{\boldsymbol H\}'=\C I_{d_0}$, which by Schur's lemma and Hermiticity is equivalent to irreducibility.
Suppose further that $\boldsymbol H$ commutes with an antiunitary operator $\mathcal T=V\mathcal K$ satisfying $\mathcal T^2=-I_{d_0}$, where $V$ is unitary with $V\overline{V}=-I_{d_0}$ and $\mathcal K$ denotes complex conjugation in the standard basis.
Then $V\overline{H_j}V^\dagger=H_j$ for all $j$, so
\[
V\overline{w(\boldsymbol H)}V^\dagger=w(\boldsymbol H),
\]
and hence $\Delta_w(\boldsymbol H)=\overline{\Delta_w(\boldsymbol H)}\in\R$ for every nonempty word $w$.

On the other hand, let $\mathcal A=U\mathcal K$ be any antiunitary operator commuting with $\boldsymbol H$.
The unitary operator $\mathcal A\mathcal T^{-1}=UV^\dagger$ belongs to $\{\boldsymbol H\}'=\C I_{d_0}$, so $U=cV$ with $c\in\C$ and $|c|=1$, and
\[
\mathcal A^2=U\overline{U}=|c|^2V\overline{V}=-I_{d_0}.
\]
Thus, no antiunitary operator commuting with $\boldsymbol H$ can square to $I_{d_0}$, which rules out a common-real basis by the criterion in Sec.~\ref{sec:pairwise}.
Moreover, for $d_0\in\{4,6\}$, Theorem~\ref{thm:unconditional-exact} gives $\ellim(4,2)=9<\infty$ and $\ellim(6,2)=15<\infty$.
Consequently, all-order reality of trace words for a set $\boldsymbol\rho$ on $\C^{d_0}$ automatically implies that every pair $(\rho_a,\rho_b)$ admits a common-real basis.

For $d_0=4$ and $n\geq4$, let $\sigma_x,\sigma_y,\sigma_z$ be the Pauli matrices, and consider the four anticommuting traceless Hermitian involutions on $\C^4$, which are unitarily equivalent to the Clifford representation in Ref.~\cite{WangGuo2026},
\begin{align*}
\Gamma_1&=\sigma_z\otimes I_2, & \Gamma_2&=\sigma_x\otimes I_2,  & 
\Gamma_3&=\sigma_y\otimes\sigma_x, & \Gamma_4&=\sigma_y\otimes\sigma_z.
\end{align*}
Define the positive-definite density operators
\begin{equation}
\label{eq:thm4-d4-states}
\rho_j=\frac{1}{4}\!\left(I_4+\frac{1}{2}\Gamma_j\right),\qquad j=1,2,3,4,
\end{equation}
whose eigenvalues are $1/8$ and $3/8$.
For $n>4$, set $\rho_k=(1-s_k)\rho_1+s_k\rho_2$ for $5\leq k\leq n$ with pairwise distinct $s_5,s_6,\ldots,s_n\in(0,1)$, which preserves positivity.
Since $\Gamma_1,\Gamma_2,\Gamma_3,\Gamma_4$ are linearly independent, Eq.~\eqref{eq:thm4-d4-states} and these convex combinations yield pairwise distinct states $\rho_1,\rho_2,\ldots,\rho_n$.
Set $V_4=I_2\otimes\mathrm i\sigma_y$ and $\mathcal T_4=V_4\mathcal K$.
Direct calculation gives
\[
V_4\overline{V_4}=-I_4,\qquad
V_4\overline{\Gamma_j}V_4^\dagger=\Gamma_j\qquad(j=1,2,3,4),
\]
so $\mathcal T_4$ commutes with $\rho_1,\rho_2,\rho_3,\rho_4$ and hence with their real convex combinations $\rho_k$ for $k>4$, while satisfying $\mathcal T_4^2=-I_4$.
Next, let $X\in M_4(\C)$ commute with $\Gamma_1,\Gamma_2,\Gamma_3,\Gamma_4$.
Then
\begin{align*}
[X,\Gamma_1]=[X,\Gamma_2]=0 &\implies X=I_2\otimes Y\quad\bigl(Y\in M_2(\C)\bigr),\\*
[X,\Gamma_3]=[X,\Gamma_4]=0 &\implies [Y,\sigma_x]=[Y,\sigma_z]=0\implies Y=cI_2\quad(c\in\C),
\end{align*}
which yields $\{\boldsymbol\rho\}'=\{\Gamma_1,\Gamma_2,\Gamma_3,\Gamma_4\}'=\C I_4$.
By the obstruction criterion above together with $\ellim(4,2)=9<\infty$, $\boldsymbol\rho$ is pairwise realifiable and has real trace words at every length without admitting a common-real basis.

For $d_0=6$ and $n=3$, consider the three linearly independent, traceless $6\times6$ Hermitian matrices~\cite{WangGuo2026}
\begin{gather*}
M_1=\operatorname{diag}(-I_2,0_2,I_2),\qquad
M_2=\begin{pmatrix}0&1&0\\1&0&1\\0&1&0\end{pmatrix}\otimes I_2,\qquad
M_3=\begin{pmatrix}0&\mathrm i\sigma_z&0\\-\mathrm i\sigma_z&0&\mathrm i\sigma_x\\0&-\mathrm i\sigma_x&0\end{pmatrix},
\end{gather*}
where $0_k$ denotes the $k\times k$ zero matrix and the spectral norms satisfy $\|M_1\|=1$ and $\|M_2\|=\|M_3\|=\sqrt2<2$, because $M_3$ is unitarily equivalent to $M_2$ via $\operatorname{diag}(\mathrm i\sigma_z,I_2,-\mathrm i\sigma_x)$.
We define three pairwise distinct, positive-definite density operators on $\C^6$ by
\begin{equation}
\label{eq:thm4-d6-states}
\rho_j=\frac{1}{6}\!\left(I_6+\frac{1}{2} M_j\right),\qquad j=1,2,3.
\end{equation}
Set $V_6=I_3\otimes\mathrm i\sigma_y$ and $\mathcal T_6=V_6\mathcal K$.
Since $(\mathrm i\sigma_y)(-\sigma_\alpha)(\mathrm i\sigma_y)^\dagger=\sigma_\alpha$ for $\alpha\in\{x,z\}$, direct verification gives
\[
V_6\overline{V_6}=-I_6,\qquad
V_6\overline{M_j}V_6^\dagger=M_j\qquad(j=1,2,3),
\]
so $\mathcal T_6$ commutes with the states in Eq.~\eqref{eq:thm4-d6-states} and satisfies $\mathcal T_6^2=-I_6$.
Next, let $X\in M_6(\C)$ commute with $M_1,M_2,M_3$.
Since $M_1$ has three distinct eigenspaces of dimension $2$, we have
\begin{align*}
[X,M_1]=0 &\implies X=\operatorname{diag}(Y_1,Y_2,Y_3)\quad\bigl(Y_1,Y_2,Y_3\in M_2(\C)\bigr),\\*
[X,M_2]=0 &\implies Y_1=Y_2=Y_3=Y,\\*
[X,M_3]=0 &\implies [Y,\sigma_z]=[Y,\sigma_x]=0\implies Y=cI_2\quad(c\in\C),
\end{align*}
which yields $\{\boldsymbol\rho\}'=\{M_1,M_2,M_3\}'=\C I_6$.
By the obstruction criterion above together with $\ellim(6,2)=15<\infty$, $\boldsymbol\rho$ is pairwise realifiable and has real trace words at every length without admitting a common-real basis.

Finally, for $d>d_0$, we embed the base set $\boldsymbol\rho$ on $\C^{d_0}$ into $\C^d$ via
\begin{equation}
\label{eq:thm4-lifted-states}
\widehat\rho_j=\rho_j\oplus 0_{d-d_0},\qquad
\widetilde\rho_j=\frac{\widehat\rho_j+I_d}{d+1},\qquad j=1,2,\ldots,n.
\end{equation}
In Eq.~\eqref{eq:thm4-lifted-states}, each $\widetilde\rho_j$ is positive definite and $\widetilde\rho_1,\widetilde\rho_2,\ldots,\widetilde\rho_n$ remain pairwise distinct.
Any common-real basis on $\C^{d_0}$ can be extended to $\C^d$ by appending the standard basis of $\C^{d-d_0}$, so $\widehat{\boldsymbol\rho}$ is still pairwise realifiable.
Moreover, $\Delta_w(\widehat{\boldsymbol\rho})=\Delta_w(\boldsymbol\rho)\in\R$ holds for every nonempty word $w$.
Applying Lemma~\ref{lem:affine}(ii) to each pair and Lemma~\ref{lem:affine}(i) for every $L\in\mathbb N_0$, we see that both pairwise realifiability and the reality of all trace words still hold for $\widetilde{\boldsymbol\rho}$.

Suppose to the contrary that $\widetilde{\boldsymbol\rho}$ admits a common-real basis.
By Lemma~\ref{lem:affine}(ii), $\widehat{\boldsymbol\rho}$ also admits a common-real basis.
In this basis, we can diagonalize $\widehat\rho_1$ via a real orthogonal transformation while keeping all $\widehat\rho_j$ real.
Since $\rho_1$ is positive definite, the $d_0$ vectors of this real orthonormal basis corresponding to the positive eigenvalues of $\widehat\rho_1$ span $\operatorname{range}(\widehat\rho_1)=\C^{d_0}\oplus\{0\}$, on which every $\widehat\rho_j$ is supported.
Restricting these $d_0$ basis vectors to $\C^{d_0}$ then gives a common-real basis for $\boldsymbol\rho$, which is a contradiction.
By Theorem~\ref{thm:simp-exact-all}, since all trace words of $\widetilde{\boldsymbol\rho}$, and likewise of $\boldsymbol\rho$, are real while no common-real basis exists, every real linear combination of these states has a repeated eigenvalue.
\end{proof}

\bibliography{references}

\end{document}